\documentclass[twocolumn,floatfix,superscriptaddress,amsmath,showkeys,aps,prb,eqsecnum,10pt]{revtex4-2}
\usepackage{bm}
\usepackage{xcolor}
\usepackage{makeidx}
\usepackage{graphicx}
\usepackage{dcolumn}
\usepackage[latin9]{inputenc}
\usepackage{color}
\usepackage{ragged2e}
\usepackage{float}
\usepackage{bbold}
\usepackage{amsmath,amssymb,amsthm,amsfonts}
\usepackage{physics}
\usepackage{mathtools}
\usepackage{xcolor}
\usepackage{listings}
\usepackage{enumitem}
\usepackage{empheq}
\usepackage{hyperref}

\hypersetup{colorlinks=true,linkcolor=blue,citecolor=blue,urlcolor=blue}

\newcommand{\bk}{\mathbf{k}}
\newcommand{\bd}{\mathbf{d}}

\begin{document}	
\title{Orbital current, excitonic, and flux phases in an  interacting two-dimensional topological model}
\author{Nei Lopes}
\email{nei@cbpf.br}
\affiliation{Centro Brasileiro de Pesquisas F\'{\i}sicas, Rua Dr. Xavier Sigaud 150, 22290-180, Rio de Janeiro, RJ, Brazil}
\author{Christopher Thomas}
%\email{chris@if.ufrgs.br}
\affiliation{Instituto de F\'isica,  Universidade Federal do Rio Grande do Sul, 91501-970, Porto Alegre, Brazil}
\author{Daniel Reyes}
%\email{rldaniel@ime.eb.br}
\affiliation{Instituto  Militar  de  Engenharia -  Pra\c{c}a  General Tib\'urcio 80, 22290-270, Praia Vermelha, Rio de Janeiro, RJ, Brazil}
\author{Edine Silva}
%\email{edinesilva@live.com}
\affiliation{Centro Brasileiro de Pesquisas F\'{\i}sicas, Rua Dr. Xavier Sigaud 150, 22290-180, Rio de Janeiro, RJ, Brazil}
\author{S\'ebastien Burdin}
%\email{sebastien.burdin@u-bourdeaux.fr}
\affiliation{Universit\'e de Bordeaux, CNRS, LOMA, UMR 5798, F-33400 Talence, France}
\author{Mucio A. Continentino}
%\email{mucio@cbpf.br}
\affiliation{Centro Brasileiro de Pesquisas F\'{\i}sicas, Rua Dr. Xavier Sigaud 150, 22290-180, Rio de Janeiro, RJ, Brazil}

%%%%%%%%%%%%%%%%%%%%%%%%%%%%%%%%%%%%%%%%%%%%%%%%%%%
\begin{abstract}
In this paper, we study the stability of flux phases on a square lattice with triangular plaquettes. We consider a two-band system which, in the non-interacting case, is a topologically non-trivial semi-metal with two Dirac points and a line of zero-energy modes connecting them. As the repulsive interaction between electrons in different sites and orbitals is turned on, we obtain a very rich phase diagram with phases distinguished by the phase of the complex order parameter. They are associated with different broken symmetries of the non-interacting model. We find a flux or loop current phase for generic values of the phase of the order parameter. The latter breaks time reversal and inversion symmetry and is associated with a finite anapole moment. The value of this magnetic moment is calculated. The other competing phases are a non-trivial topological semi-metal with orbital currents but no net charge transport in the bonds. We find also a gapped excitonic phase that preserves time reversal symmetry. The effects of the magnitude of the interaction, hybridization, band splitting, doping, and finite temperatures are investigated, and the expected thermodynamical behavior is discussed. The phase transitions among the different phases can be either continuous or discontinuous. The model provides a simple realization of a {\it hidden order transition} for multi-band systems, with a large specific-heat jump related to the  amplitude of the order parameter and a small observable orbital magnetic moment in the plaquettes.
\end{abstract}
%%%%%%%%%%%%%%%%%%%%%%%%%%%%%%%%%%%%%%%%%%%%%%%%%%%
	
\date{\today}
\maketitle

%%%%%%%%%%%%%%%%%%%%%%%%%%%%%%%	
\section{Introduction}
%%%%%%%%%%%%%%%%%%%%%%%%%%%%%%%

Understanding the emergence of collective quantum phenomena in quantum materials remains a central challenge in condensed-matter physics. Quantum materials encompass strongly correlated electronic systems, in which charge, spin, and orbital degrees of freedom are intertwined with lattice symmetries, as well as systems with non-trivial electronic band topology. These systems can host unconventional superconductivity, quantum spin liquids, hidden-order phases, topological insulators, and Weyl semi-metals. Some of these states host non-trivial boundary excitations; for example, topological insulators can support conducting boundary states despite an insulating bulk.

A central question is how interaction-driven symmetry breaking modifies band topology, and conversely whether topological band structures favor unusual orbital ordering. Such interplay provides a microscopic bridge between two complementary descriptions of quantum matter: spontaneous order in real space and geometric or topological properties in momentum space~\cite{Keimer2015,Chatterjee2017}.

To make this connection concrete, it is useful to begin with interaction-driven orbital phases on the square lattice. Quantum flux phases were proposed by I. Affleck and J. B. Marston as candidate ground states of correlated square-lattice models in a large-$n$ treatment of the Hubbard--Heisenberg model~\cite{Marston1989}.

Related studies subsequently explored flux solutions in the $t$--$J$ model~\cite{Ubbens1992}. These mean-field flux patterns arise from complex bond expectation values and phases accumulated around plaquettes. They must nevertheless be distinguished from physical circulating charge currents, which require an evaluation of the appropriate current operator: an emergent gauge flux is not automatically an electromagnetic flux~\cite{Wen2010}.

The possibility that electronic correlations produce observable circulating currents became especially relevant in discussions of the cuprate pseudogap. The possible role of loop-current fluctuations in superconducting pairing has also been examined, with important limitations identified~\cite{Palle2024}. Initially motivated by the search for an explanation of the pseudogap state in high-$T_\text{C}$ cuprates, local loop-current states were proposed as intra-unit-cell instabilities that break discrete symmetries while preserving lattice translations~\cite{Varma2006}.

Depending on its symmetry, such an ordered state may break inversion and time-reversal symmetries and generate orbital magnetic moments within the unit cell. Experimental signatures discussed in connection with loop-current or related unconventional order have also been reported in other materials, including iridates~\cite{Varma1997,Simon2002,Simon2003,Fauque2006,Bourges2011,Bourges2022,Bounoua2026,Jeong2017,Zhao2016}. Such symmetry statements apply to the particular magnetoelectric loop-current pattern under consideration, not to every possible flux phase. Moreover, experimental indications of broken symmetry do not, by themselves, establish a unique microscopic arrangement of currents~\cite{Palle2024}.

The experimental motivation is strengthened by the difficulty of distinguishing weak orbital magnetism from conventional spin order. Polarized-neutron measurements have reported translation-preserving magnetic order in underdoped cuprates and unconventional magnetic order in layered iridates~\cite{Fauque2006,Jeong2017}. At the reconstructed surface of Sr$_2$RuO$_4$, depth-resolved muon-spin measurements have revealed weak static magnetism that has been interpreted in terms of orbital loop currents~\cite{Fittipaldi2021}. However, polarized-neutron measurements on some underdoped cuprate samples have reported no corresponding loop-current signal within their experimental sensitivity~\cite{Croft2017}.
Together, these findings motivate microscopic models in which self-consistent order parameters can be compared with physical currents and orbital magnetic moments.

Beyond their local symmetry signatures, orbital orders can also modify the electronic band structure, opening a connection to its geometry and topology in momentum space. Topological band phases can be characterized by the geometry of Bloch eigenstates, including Berry curvature and, for a suitable isolated set of occupied bands, Chern numbers; bulk-boundary correspondence then connects some nontrivial bulk invariants with protected boundary phenomena under the relevant conditions~\cite{Haldane1988,Kane2005,Laughlin1981,Bernevig2013}. 

These real-space and momentum-space perspectives become closely connected when interactions generate complex orbital correlations that reconstruct the Bloch Hamiltonian and can change its topological character. Indeed, interaction-driven topological phases have been proposed in extended Hubbard models, where spontaneous electronic ordering produces a quantum Hall response without an externally imposed magnetic flux~\cite{Raghu2008}.
This motivates a joint analysis of orbital-current order, band geometry, and orbital response as distinct but potentially coupled aspects of the same electronic state~\cite{He2012,Piechon2016,Raoux2014,Raoux2015}.

The challenge of identifying an unconventional orbital order is exemplified by the hidden-order transition of the heavy-fermion compound URu$_2$Si$_2$. The heavy-fermion material URu$_2$Si$_2$ exhibits a phase transition near $T_0\simeq17.5\,$K, associated with a hidden-order phase whose microscopic order parameter remains debated. A particularly relevant proposal by Chandra~\emph{et al.} attributed this phase to incommensurate orbital antiferromagnetism associated with circulating currents between uranium sites~\cite{Chandra2002,Mydosh2011}. Neutron-scattering searches did not detect the predicted elastic orbital-current signal within their experimental sensitivity, however, so this remains a proposed microscopic explanation rather than an established identification~\cite{Wiebe2004}. 
Remarkably, hidden-order has initially been described as an antiferromagnetic phase following the observation of a small magnetic moment (of around 0.03$\mu_B$ per U-atom) forming a long-range order~\cite{Broholm1987}, but this small moment cannot explain the relatively large entropy (around 0.3 Rln(2) per mole of U-atom) associated with the transition. Furthermore, the intrinsic versus extrinsic origin of this small magnetic moment is still under debate. The unresolved microscopic identification of this phase illustrates the value of calculating current operators and magnetic observables explicitly, alongside the electronic spectrum, when assessing proposed orbital-order mechanisms. In a recent paper~\cite{Herrera2023}, STM measurements revealed the existence of a surface state in URu$_2$Si$_2$.

Taken together, these developments motivate examining interaction-driven orbital order and band topology within a common minimal lattice Hamiltonian. The aim of this work is to investigate the interplay between orbital-current ordering and electronic band topology. While current-loop states arise in correlated-electron systems,  band topology can already emerge in non-interacting models. Here we ask how interactions modify both local orbital ordering and bulk band topology, and whether the corresponding phases coexist or compete in the self-consistent solutions. We distinguish complex inter-orbital coherence and emergent flux from physical charge currents, and separate symmetry-breaking observables from topological invariants.

We introduce a two-orbital band model with interactions and employ a mean-field decoupling to determine the self-consistent solutions and assess their stability~\cite{Lopes2021,Lopes2023}. We examine the topological properties of the resulting bands and investigate the possible formation of local current-loop states. We discuss the phase diagrams and the interplay between band topology and current-loop ordering. We calculate observables relevant to orbital ordering, including local magnetic moments and thermodynamic responses. In this way, the analysis connects the self-consistent orbital coherence and flux-like phases with their current patterns, stability, and possible topological properties.

The paper is organized as follows: Sec.~\ref{model} introduces the two-orbital model. Sec.~\ref{non_int_case} examines the non-interacting band structure, followed by the interacting problem in Sec.~\ref{int_case}. Sec.~\ref{topological_prop_pi_over_2_phase} discusses the topological properties of the $\theta=\pi/2$ phase, while in Sec.~\ref{topological_prop_zero_phase} we present the symmetries that characterize the \textit{excitonic insulator} phase. Sec.~\ref{loop_current_and_mag_moments} analyzes loop currents and the associated orbital magnetic moments and addresses the symmetries of the model. Sec.~\ref{self_consistent_solution} presents the self-consistent solutions, and Section~\ref{conclusions} summarizes the conclusions. The Appendices provide additional details on the current operator, correlation functions, and orbital currents.

%%%%%%%%%%%%%%%%%%%%%%%%%%%%%%%%%
\section{Model}\label{model}
%%%%%%%%%%%%%%%%%%%%%%%%%%%%%%%%%

\begin{figure}[t]
\centering
\includegraphics[width=0.7\columnwidth]{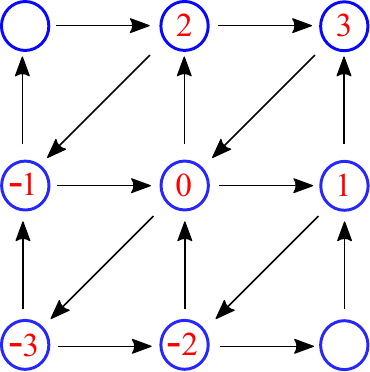}
\caption{(Color online) Schematic for a two-orbital system in the square lattice. The  interactions along one of the diagonals, eventually allow for circulating currents in triangular plaquettes, as indicated by the arrows. \label{fig1}}
\end{figure}

We consider a two-orbital system of spinless electrons in a square lattice. The Hamiltonian describing  the system is given by,
\begin{align}
\label{h0}
\mathcal{H}_0&= \epsilon_s\sum_{i}  n^c_i + \epsilon_p \sum_{i}  n^p_i -\sum_{i,j} t_{ij}^s c^+_i c_j -\mu \sum_{i} (n^c_i+n^p_i) \nonumber
\\
&-\sum_{i,j} t_{ij}^p p^+_i p_j +\sum_{i,j} (V_{ij} c^+_i p_j +V_{ij}^* p^+_j c_i),
\end{align}
where electrons occupy $c$ and $p$ orbitals of opposite inversion parities. In the second-quantization formalism, $c_{i,j}$ ($c_{i,j}^\dagger$) and $p_{i,j}$ ($p_{i,j}^\dagger$) are the annihilation (creation) operators of $c$ and $p$ electrons, respectively, in a given site $i$ or $j$. The energies $\epsilon_{s,p}$ are local energies, $n^c_i=c^+_i c_i$ and $n^p_i=p^+_i p_i$ are number operators for each orbital. We consider an intra-orbital hopping $t^{\alpha}_{ji}=(t^{\alpha}_{ij})^*$ with $\alpha=s,p$ and $\mu$ is the chemical potential.   We assume a real oriented inter-orbital hybridization with $V_{ij}=-V_{ji}$, and $V_{ii}=0$ between nearest-neighbor and next-nearest neighbor along one diagonal of the square lattice (Fig.~\ref{fig1}). The sums run over both orientations of the bonds. We neglected the next-nearest-neighbor hopping for simplicity, as it does not alter the symmetries of the model.

The interaction between electrons in different orbitals and different sites is described by an additional term to the original Hamiltonian $(\mathcal{H}_0)$ in the form,
\begin{equation}\label{hI}
\mathcal{H}_I= \sum_{i,j} U_{ij} c^+_i c_i p^+_jp_j 
\end{equation}
where $U_{ij}$ is a short-range interaction, that we assume to be real and repulsive, $U_{ij}>0$. In addition to nearest-neighbor interactions, we include next-nearest-neighbor interaction along one diagonal of the square lattice, as shown in Fig.~\ref{fig1}. This gives rise to triangular plaquettes that eventually allow for circulating currents. In the model, the bare  hybridization and interaction present the same types of terms.

Therefore, the complete Hamiltonian is,
\begin{equation}\label{htot}
\mathcal{H}= \mathcal{H}_0+\mathcal{H}_I 
\end{equation}
where $\mathcal{H}_0$ and $\mathcal{H}_I$ are given in Eq.~(\ref{h0}) and Eq.~(\ref{hI}), respectively.

%%%%%%%%%%%%%%%%%%%%%%%%%%%%%%%%%%%%%%%%%%%%%%%%%%%%%%%%%%%%%%%%
%%%%%%%%%%%%%%%%%%%%%%%%%%%%%%%%%%%%%%%%%%%%%%%%%%%%%%%%%%%%%%%%

%%%%%%%%%%%%%%%%%%%%%%%%%%%%%%%%%%%%%%%%%%%%%%%%%%%
\section{Non-interacting system}\label{non_int_case}
%%%%%%%%%%%%%%%%%%%%%%%%%%%%%%%%%%%%%%%%%%%%%%%%%%%

Initially, let us consider the non-interacting case where $U_{ij} = 0$. Due to the antisymmetric nature of the hybridization, that is, $V_{ij}=-V_{ji}$, the non-interacting system exhibits non-trivial topological properties. To show this, we first  obtain the dispersion relations of the two-band system. Diagonalizing $\mathcal{H}_0$, we obtain two hybridized bands as follows,
\begin{equation}
\label{dispersions}
\omega_{1,2}(\mathbf{k})\!=\! \frac{1}{2}\lbrack E_s(\mathbf{k})+E_p(\mathbf{k}) \pm \sqrt{(E_s(\mathbf{k})-E_p(\mathbf{k}))^2+4|v(\mathbf{k})|^2} \rbrack
\end{equation}
where the bare-band dispersions are given by
\begin{align}\label{bands}
E_s(\mathbf{k})&=\epsilon - 2 t (\cos k_x + \cos k_y) \\ \nonumber
E_p(\mathbf{k})&=-\epsilon +2 t (\cos k_x + \cos k_y)~, 
\end{align}
and the  $\mathbf{k}$-dependent hybridization, $v(\mathbf{k})= i V(\mathbf{k})$ with,
\begin{equation}\label{vk}
V(\mathbf{k})= -2 V(\sin k_x + \sin k_y)-2 V_d \sin(k_x+k_y).
\end{equation}

The mixing $v(\mathbf{k})$  is antisymmetric and purely imaginary, which preserves the time reversal symmetry and spatial inversion invariance of the Hamiltonian $\mathcal{H}_0$. Note, from Eq.~(\ref{vk}), that we have included the bare hybridization between next nearest neighbors along one of the diagonals of the lattice, as shown in Fig.~\ref{fig1}.  In the full problem the interaction along the diagonal is essential to avoid charge accumulation at the lattice points, as we discuss later. Here we choose  $V_d=\sqrt{2} V$ to be consistent with the interacting case discussed later.

For simplicity, we treat the particle-hole symmetric problem that corresponds to choosing,  $\epsilon_s=-\epsilon_p=\epsilon$ and $t^s=-t^p=t$. All parameters here are given in units of the hopping $t$. 

Then, the non-interacting Hamiltonian $\mathcal{H}_0$,  in \textit{momentum} space, can be written in terms of Pauli matrices as
\begin{equation}\label{h0sigma}
\mathcal{H}_0(\mathbf{k})= E(\mathbf{k})\sigma^z-V(\mathbf{k})\sigma^y
\end{equation} 
where $E(\mathbf{k})=E_s(\mathbf{k})$, with $\mathbf{k}=(k_x,k_y)$.

\begin{figure}[t]
\centering
\includegraphics[width=0.9\columnwidth]{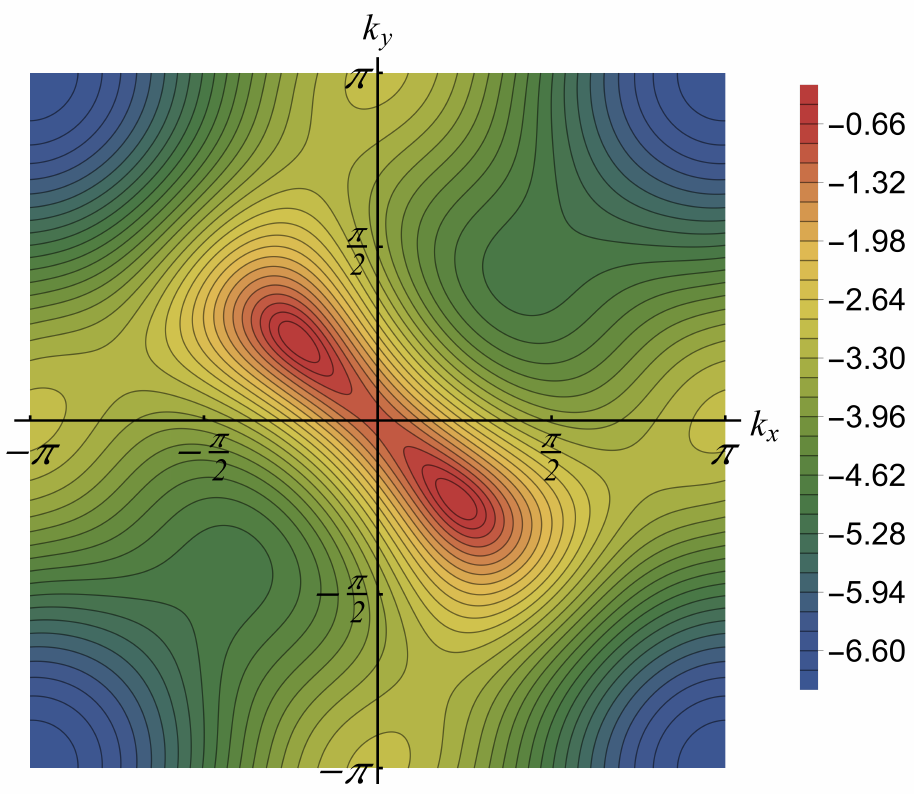}
\caption{(Color online) Contour plot of the lower hybrid band of the non-interacting system, showing the nodal points at zero energy along the line $k_y=-k_x$, for $t=1.0$, $V/t=1.0$ and $\epsilon/t=3.0$. The system is a topological semi-metal for $\epsilon/4t<1.0$.}\label{fig2}
\end{figure}

The dispersion relations in Eq.~(\ref{dispersions}) are the eigenvalues of  the matrix $\mathcal{H}_0(\mathbf{k})$, in Eq.~(\ref{h0sigma}). A contour plot of the hybridized bands for $t=1.0$, $V/t=1.0$ and $\epsilon/t=3.0$ is shown in Fig.~\ref{fig2}.
There are two Weyl-like, Dirac points along the line $k_y=-k_x$ at $\pm k_0=\arccos(\epsilon/4t)$. These Dirac points merge at $\epsilon/4t=1.0$, at  $k_0=0$, signaling a topological transition. When $\epsilon/4t<1.0$, the system is a topological semi-metal and for $\epsilon/4t>1.0$ a trivial insulator.

\begin{figure}[b]
\centering
\includegraphics[width=0.9\columnwidth]{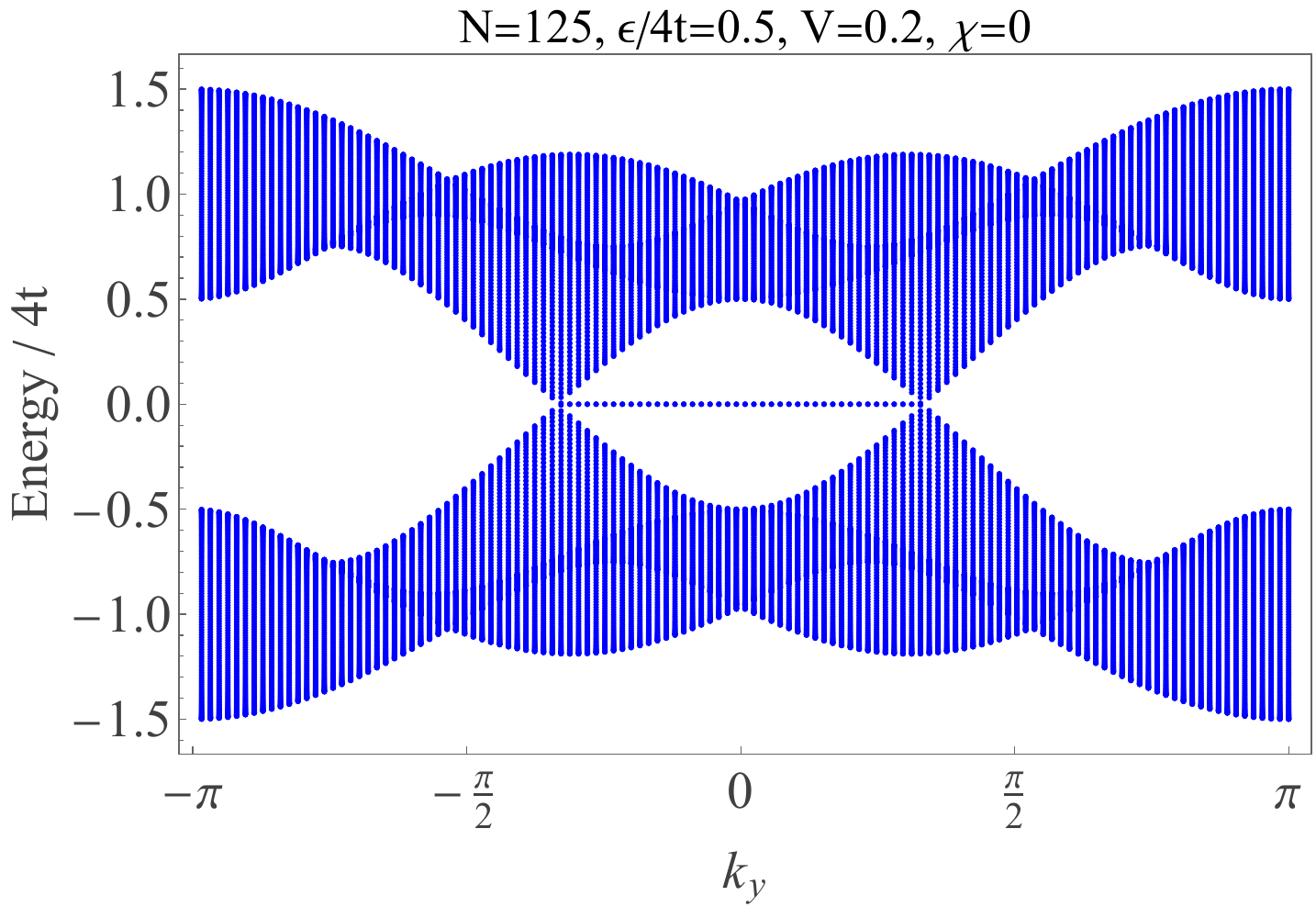}
\caption{(Color online) Normalized energy spectra of eigenvalues of the non-interacting two-band square-lattice with diagonal hybridization (Eq.~(\ref{vk})). We use cylindrical boundary conditions (open in $x$-direction and periodic in $y$-direction) for a system with $N = 125$, $\epsilon/4t = 0.5$, and $V/t = 0.2$. Notice a line of zero-energy modes connecting the two Dirac points. These zero-energy modes are surface states at the edges of the cylinder and characterize the non-trivial topological character of the semi-metal phase for values of $\epsilon/4t < 1.0$.}\label{fig3}
\end{figure}

The non-trivial topological character of the phase for $\epsilon/4t<1.0$ can be verified in different ways. Here, we obtain the energy spectrum of the lattice in a cylindrical geometry, with open boundary conditions in the $x$-direction and periodic boundary conditions in the $y$-direction. For $\epsilon/4t < 1.0$, the system presents a line of zero-energy modes between the two Dirac points, as shown in Fig.~\ref{fig3}. These zero-energy modes are surface states on the edges of the cylinder, as can be seen by their wave functions (not shown). They are a consequence of the more general chiral symmetry of the Hamiltonian $\mathcal{H}_0$ in Eq.~(\ref{h0sigma}).
%%%%%%%%%%%%%%%%%%%%%%%%%%%%%%%%%%%%%%%%%%%%%%%%%%%%%%%%%%%%%%%%
%%%%%%%%%%%%%%%%%%%%%%%%%%%%%%%%%%%%%%%%%%%%%%%%%%%%%%%%%%%%%%%%
%%%%%%%%%%%%%%%%%%%%%%%%%%%%%%%%%%%%%%%%%%%%%%%%%%%%%%%%%%%%%%%%
%%%%%%%%%%%%%%%%%%%%%%%%%%%%%%%%%%%%%%%%%%%%%%%%%%%%%%%%%%%%%%%%

For the cylinder, the chiral symmetry $\Sigma \mathcal{H}_0(\mathbf{k}) \Sigma^{-1}=-\mathcal{H}_0(\mathbf{k})$ where $\Sigma=\sigma_x$, at a fixed $k_y$, guarantees that for each $k_y$ that supports a finite winding number, there is a zero-energy bound state. This is the case for values of $k_y$  between the Dirac points shown in  Fig.~\ref{fig3}. In this interval there is a flat band of dispersionless non-propagating energy states, with zero group velocity, pinned at zero energy by the chiral symmetry. This is in close analogy to graphene zig-zag edge flat bands~\cite{zigzag}.

On the other hand, for $\epsilon/4t>1.0$, the system becomes a trivial gapped insulator. At the topological transition $\epsilon/4t=1.0$, there is a semi-Dirac point  with a dispersion that is quadratic in \textit{momentum} along the line $k_y=-k_x$ and linear in the perpendicular direction~\cite{Montambaux2009}. The distance between the Dirac points in \textit{momentum} space, along the line $k_y=-k_x$ can be written as $\Delta k=4(1-(\epsilon/4t))^{1/2}$. The velocity of the Dirac fermions along this line also vanishes as $v_F \propto (1-(\epsilon/4t))^{1/2}$. 

As the Dirac points approach, we can define a characteristic length $\xi \propto 1/\Delta k= (1-(\epsilon/4t))^{-1/2}$ that diverges at the topological transition with a critical exponent $\nu=1/2$. Since the softer direction determines the critical behavior at the topological transition, we identify the dynamical critical exponent $z=2$. This topological phase transition is in the same universality class of the band-filling Lifshitz transition in electronic systems~\cite{Continentino_2017}.

%%%%%%%%%%%%%%%%%%%%%%%%%%%%%%%%%%%%%%%%%%%%%%%%%%%%%%%%%%%%%%%%%%%%%%%%%%%%%
\section{Interacting case}\label{int_case}
%%%%%%%%%%%%%%%%%%%%%%%%%%%%%%%%%%%%%%%%%%%%%%%%%%%%%%%%%%%%%%%%%%%%%%%%%%%%%

From now on, we consider the full interacting problem  given by the Hamiltonian, Eq.~(\ref{htot}). We study how the many-body interactions  modify the topological properties of the non-interacting system discussed previously. We investigate the possible emergence of a flux phase with current loops in the system. We find and characterize the different phases  that appear as the relevant parameters of the model  change and consider the effects of finite temperature  and deviations from half-filling in the phase diagrams.

For this purpose, we decouple the interacting Hamiltonian term ($\mathcal{H}_I$), Eq.~(\ref{hI}), within the mean-field approximation to obtain:
\begin{equation} \label{hint}
\tilde{\mathcal{H}}_I= -\sum_{i,j} \left( \chi_{ij}c^+_ip_j +\chi^*_{ij}p^+_jc_i - \frac{|\chi_{ij}|^2}{U_{ij}} \right),
\end{equation} 
where $\chi_{ij}=|U_{ij}\langle c^+_ip_j \rangle| e^{i \theta}$ is the complex order parameter of the flux phase that will be determined self-consistently. This contribution comes from the Fock channel only, whereas the Hartree terms have been suppressed. We  consider $U_{ij} = U >0  $, recalling that this interaction acts among nearest-neighbors and next-nearest-neighbors along one diagonal of the square lattice, as shown in Fig.~\ref{fig1}.

We consider the flux phase pattern shown in Fig.~\ref{fig1}, which has been used to study loop currents in doped antiferromagnets, such as cuprates, and also in iridate materials~\cite{Scheurer2018,Bourges2022,Bounoua2026} 
. We  add a uniform phase $\theta$ to the effective interaction $\chi_{ij}$ according to the usual convention that if the interaction is in the same direction of the arrow, the phase $\theta$ is positive and vice-versa~\cite{Ubbens1992}. This transformation preserves gauge invariance and the phase $\theta$ plays the role of a  time reversal symmetry breaking parameter.

The complete Hamiltonian, after mean-field decoupling, can be written, in \textit{momentum} space, in terms of Pauli matrices as follows,
\begin{equation}\label{Pauli3}
\tilde{\mathcal{H}}(\mathbf{k},\theta) = \mathbf{d} . \mathbf{\sigma} = E(\mathbf{k}) \sigma_z -V(\mathbf{k})\sigma_y+\gamma(\mathbf{k},\theta)\sigma_x,
\end{equation}
where the vector $\mathbf{d}=(d_x,d_y,d_z) \equiv (\gamma,-V,E)$. $ E(\mathbf{k})=E_s(\mathbf{k})$ is the $s$-band dispersion, defined by Eq.~(\ref{bands}), and the mixing $V(\mathbf{k})$ by Eq.~(\ref{vk}). The quantity  $\gamma(\mathbf{k},\theta)$, which originates from the interaction term, is given by,
\begin{align}\label{gamma}
\gamma(\mathbf{k},\theta)=-\bigg(\chi_{0,-1} e^{-i \theta -i k_x}+\chi_{0,1} e^{i \theta +i k_x}+\chi_{0,-2}
e^{-i \theta -i k_y}\nonumber
\\ +\chi_{0,2} e^{i \theta +i k_y}+\tilde{\chi}_{0,-3} e^{i \theta -i
\left(k_x+k_y\right)}+\tilde{\chi}_{0,3} e^{i \left(k_x+k_y\right)-i \theta }\bigg).
\end{align}

We assume equal amplitudes $\chi$ along the $x$ and $y$ directions. Along the diagonal we take $\tilde{\chi}=\sqrt{2}\chi$~\cite{Chatterjee2017}, as with the bare diagonal hybridization, $V_d = \sqrt{2} V$ in Section III. Then, we can rewrite Eq.~(\ref{gamma}) as,
\begin{align}\label{gamma_complete}
\gamma(\mathbf{k},\theta)&=-2\chi \bigg( \cos(k_x+\theta)+\cos(k_y+\theta)\nonumber
\\&+ \sqrt{2} \cos(k_x+k_y-\theta) \bigg).
\end{align}
Notice that for $\theta=\pi/2$, we get
\begin{equation}\label{gamma_pi_over_2}
\gamma(\mathbf{k},\pi/2)=2\chi \left( \sin k_x+\sin k_y - \sqrt{2}\sin(k_x+k_y)\right),
\end{equation}
which resembles an antisymmetric hybridization between orbitals in different sites, see Eq.~(\ref{vk}). Notice that the interaction term $\gamma(\mathbf{k},\pi/2)$, Eq.~(\ref{gamma_pi_over_2}), vanishes along the line $k_y=-k_x$, as the bare hybridization $V(\mathbf{k})$, Eq.~(\ref{vk}). 
%%%%%%%%%%%%%%%%%%%%%%%%%%%%%%%%
\begin{figure}[t]
\centering
\includegraphics[width=0.9\columnwidth]{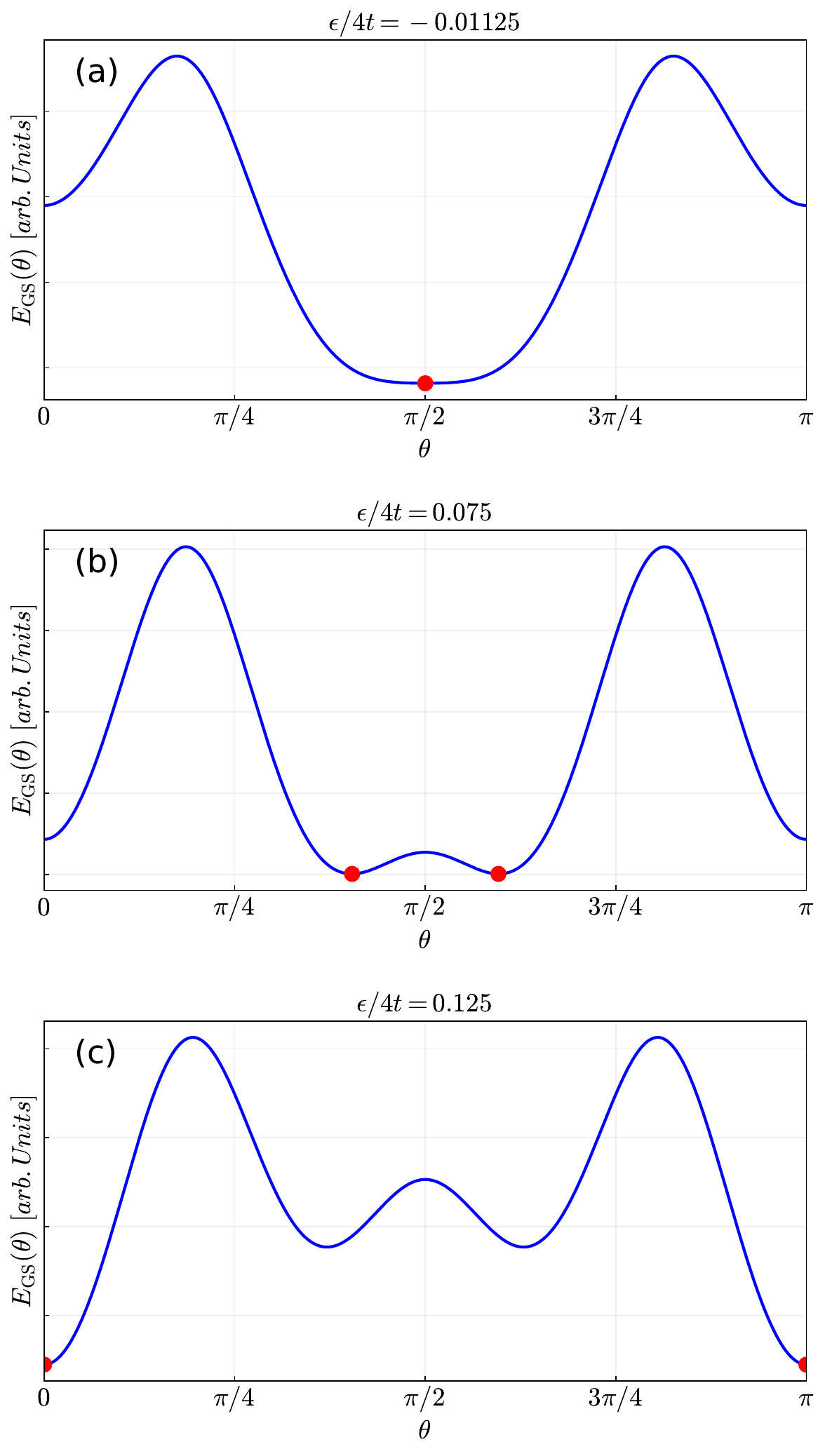}
\caption{(Color online) Ground state energy ($E_{\text{GS}}$) of the complete Hamiltonian as a function of the phase $\theta$ for fixed $t = 1.0$, $\chi/t = 1.0$,  $V/t = 0.5$, and different values of  $\epsilon/4t$. (a)~For $\epsilon<\epsilon_1$, the phase with $\theta=\pi/2$ is always the most stable (red circle). (b)~As $\epsilon$ increases, $\epsilon_1<\epsilon$, two new degenerate minima (red circles) appear at $\pi/2 \pm \gamma$. (c)~For $\epsilon >\epsilon_2$, $\theta=0$ or $\theta = \pi$ (red circles) is the most stable phase (degenerate). For the parameters above, $\epsilon_1/4t=-0.01125$ and $\epsilon_2/4t=0.0725$ } \label{fig4}
\end{figure}
%%%%%%%%%%%%%%%%%%%%%%%%%%%%%%%%%%%%
Notice that in the interacting problem, time reversal is broken for any value of the phase $\theta\ne 0$, by the term $\gamma(\mathbf{k})$. The chiral symmetry of $\mathcal{H}_0$ is broken even for $\theta=0$. 

The dispersion relations of the complete system, for an arbitrary $\theta$, can be easily obtained by diagonalizing  the Hamiltonian, Eq.~(\ref{Pauli3}) and are given by $\omega_{1,2}(\mathbf{k},\theta)=\pm |\mathbf{d}(\mathbf{k},\theta)|$

Fig.~\ref{fig4} shows the ground state energy of the system as a function of the phase $\theta$ for fixed values of the order parameter $\chi$, the hopping $t$ and hybridization $V$,  for different values of the ratio $\epsilon/4t$. For $\epsilon <\epsilon_1$, the phase with $\theta=\pi/2$ is always the most stable, Fig.~\ref{fig4}~(a). As $\epsilon$ increases, for $\epsilon_1<\epsilon<\epsilon_2$, the phase with $\theta = \pi/2$ gives place to a new phase with $\theta= \pi/2 \pm \gamma$  through a continuous second-order phase transition, see Fig.~\ref{fig4}~(b). At $\epsilon=\epsilon_2$ this phase exchanges stability with the time reversal symmetric phase, $\theta=0$, in a first-order transition. Upon further increasing the values of $\epsilon$, the phase where $\theta=0$ or $\theta = \pi$ is always the most stable one, see Fig.~\ref{fig4}~(c). For the value of the parameters in Fig.~\ref{fig4}, $\chi/t=1$ and $V/t=0.5$,  we have $\epsilon_1/4t=-0.01125$ and $\epsilon_2/4t=0.0725$. 

A common feature shared by the two-dimensional, non-interacting problem and $\theta=\pi/2$ phase is a divergent orbital susceptibility~\cite{Raoux2014,Raoux2015} due to the presence of the Dirac modes. This can be easily verified by computing the difference in ground state energy in the presence of an externally applied magnetic field $B$, 
\begin{equation}\label{app_mag_field}
E(B)-E(0)=-\zeta(-1/2)\frac{\sqrt{2}e^{3/2}}{2 \pi \sqrt{\hbar}}B^{3/2}\sum\limits_{nodes}v_{eff}^{node}
\end{equation}
where $v_{eff}^{node}=\sqrt{v_{\parallel}v_{\perp}}$ calculated at each node. As $\epsilon \rightarrow 4t$ the  nodes merge and $v_{parallel} \rightarrow 0$ at each. This result is  a generalization of the result of McClure~\cite{McClure1956} for graphene. The second derivative of $E(B)$ with respect to $B$ gives a diverging susceptibility as $B \rightarrow 0$.

%%%%%%%%%%%%%%%%%%%%%%%%%%%%%%%%%%%%%%%%%%%%%%%%%%%%%%%%%%%%%%%%%%%%%%%%%%%%%%%%%%%%%%%%%%%%%%%%%%%%
\section{The $\theta=\pi/2$ phase: Topological properties}\label{topological_prop_pi_over_2_phase}
%%%%%%%%%%%%%%%%%%%%%%%%%%%%%%%%%%%%%%%%%%%%%%%%%%%%%%%%%%%%%%%%%%%%%%%%%%%%%%%%%%%%%%%%%%%%%%%%%%%%%

\begin{figure}[!h]
\centering
\includegraphics[width=0.82\columnwidth]{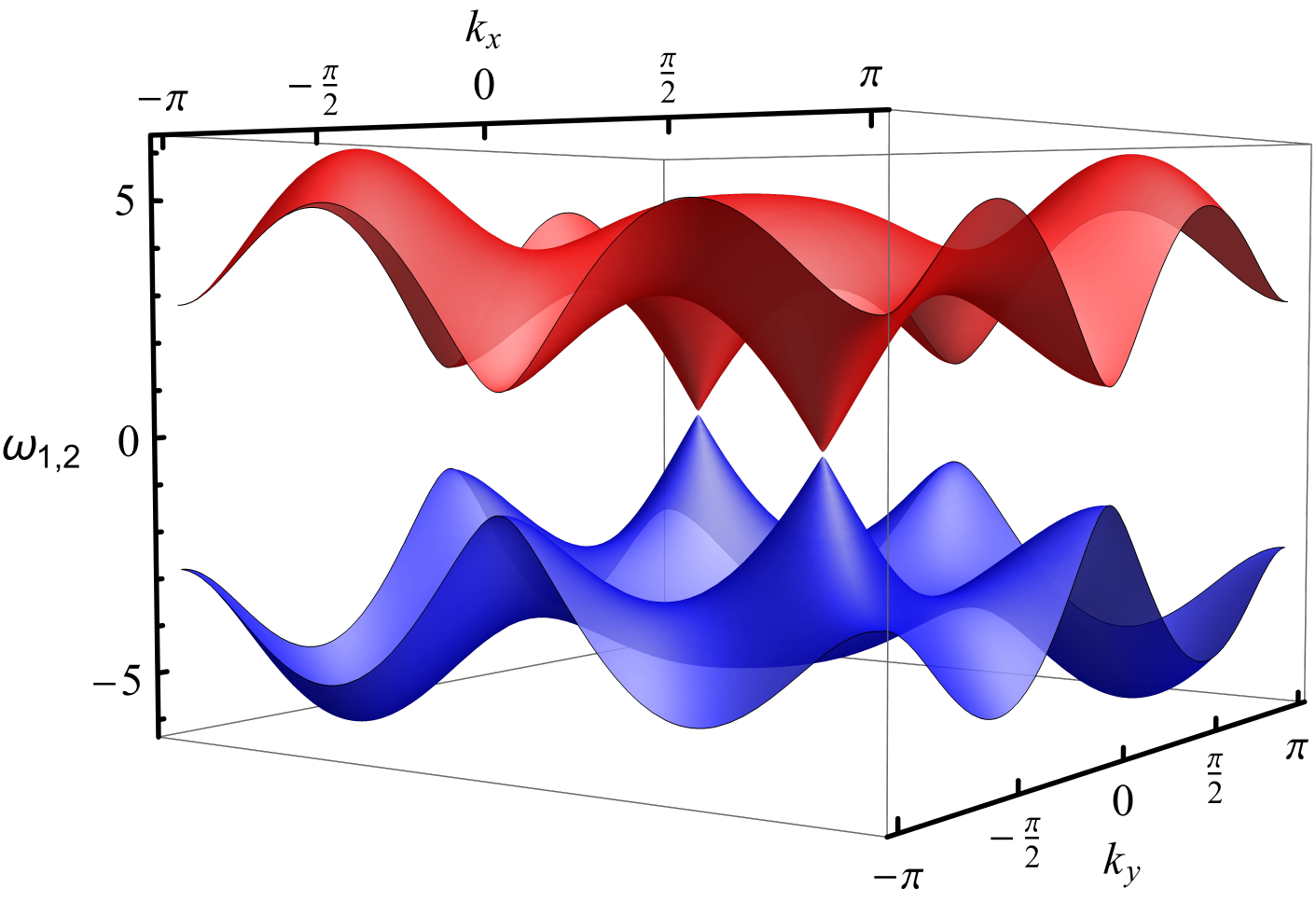}
\caption{(Color online) Dispersion relations for the interacting model in the $\theta=\pi/2$ phase, for fixed representative parameters $t = 1.0$, $\chi/t = 1.0$, $\epsilon/t= -1.2$,  $\tilde{V}/t = \sqrt{2} V/t$, and $V = 0.5$. One can see two Dirac points, in an otherwise gapped band structure. Their presence implies that the phase with $\theta = \pi/2$ preserves the non-trivial topological properties, in analogy to the non-interacting case.} \label{fig5}
\end{figure}

Throughout this section we discuss the properties of the  $\theta=\pi/2$ phase.  
Notice, from Eq.~(\ref{gamma_pi_over_2}), that along the off-diagonal $k_y = -k_x$ we recover the two Dirac points  of the non-interacting model (see Fig.~\ref{fig5}). The dispersion relations for $\theta=\pi/2$ and representative values of the parameters are shown in Fig.~\ref{fig5}. The two Dirac points, along the line $k_y=-k_x$ are protected by inversion symmetry. For any other value of $\theta \ne \pm \pi/2$, the system opens a gap at the Dirac points.
%%%%%%%%%%%%%%%%%%%%%%%%%%%%%%%%%%%%%%%%%%%%%%%%%%%%%%%%
%%%%%%%%%%%%%%%%%%%%%%%%%%%%%%%%%%%%%%
%%%%%%%%%%%%%%%%%%%%%%%%%%%%%%%%%%%%%%%%%%%%%%%%%%%%%%%%%%%%%%%
\begin{figure}[b]
\centering
\includegraphics[width=0.82\columnwidth]{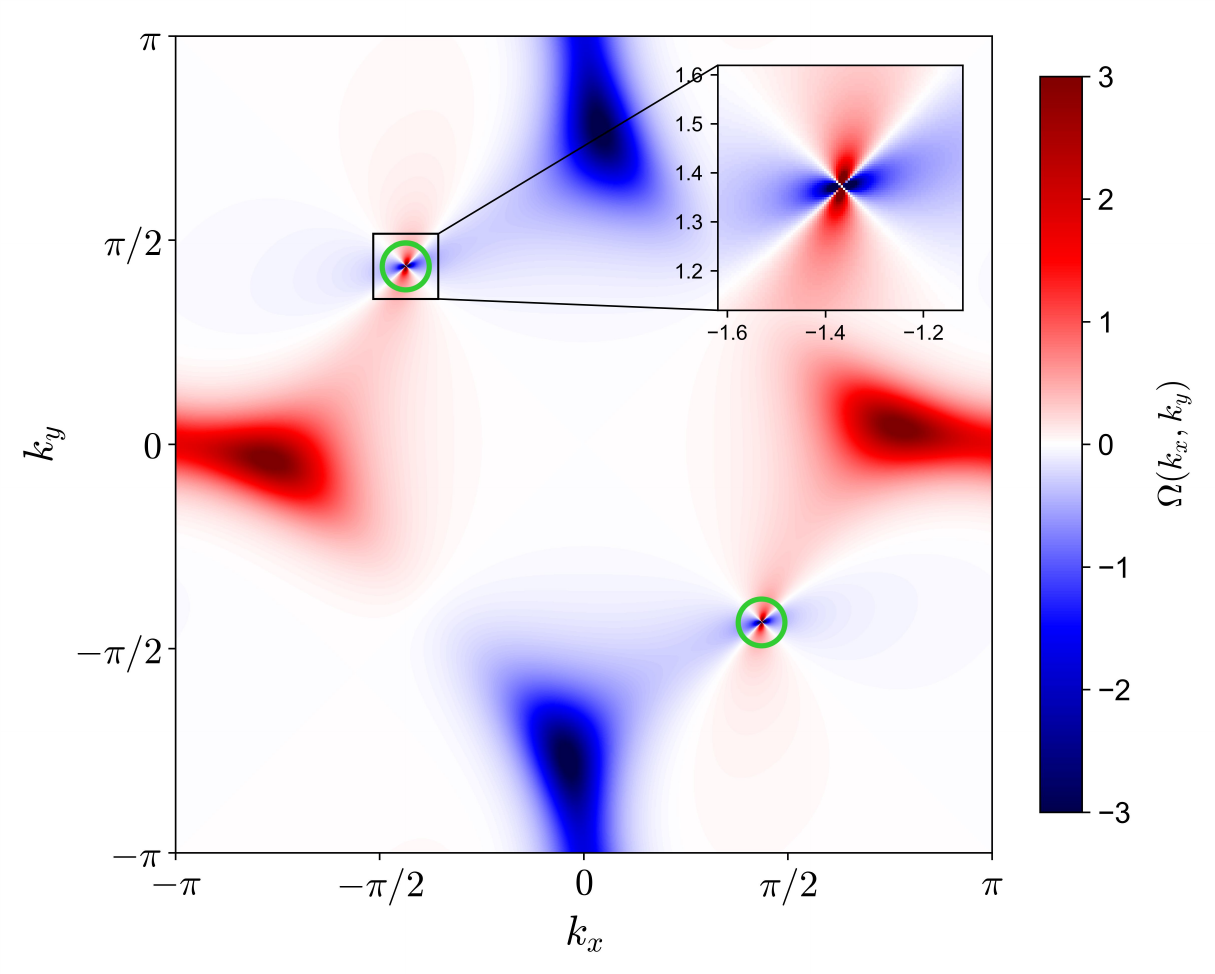}
\caption{(Color online) Berry curvature map ($\Omega$) for $\epsilon/4t=0.2$, $V/t=0.2$, $\chi/t=0.5$ and $\theta=\pi/2$ as a function of $k_x$ and $k_y$. The inset shows the zoom close to a Dirac point. Although the Berry curvature map is non-trivial over the Brillouin zone, the Chern number is zero, due to cancellations when integrated out.} 
\label{fig6}
\end{figure}
%%%%%%%%%%%%%%%%%%%%%%%%%%%%%%%%%%%%%%%%%%%%%%%%%%%%%%%%%%%%%
%%%%%%%%%%%%%%%%%%%%%%%%%%%%%%%%%%%%%%%%%%%%%%%%%%%%%%%%%%%%%%
\begin{figure}[b]
\centering
\includegraphics[width=0.82\columnwidth]{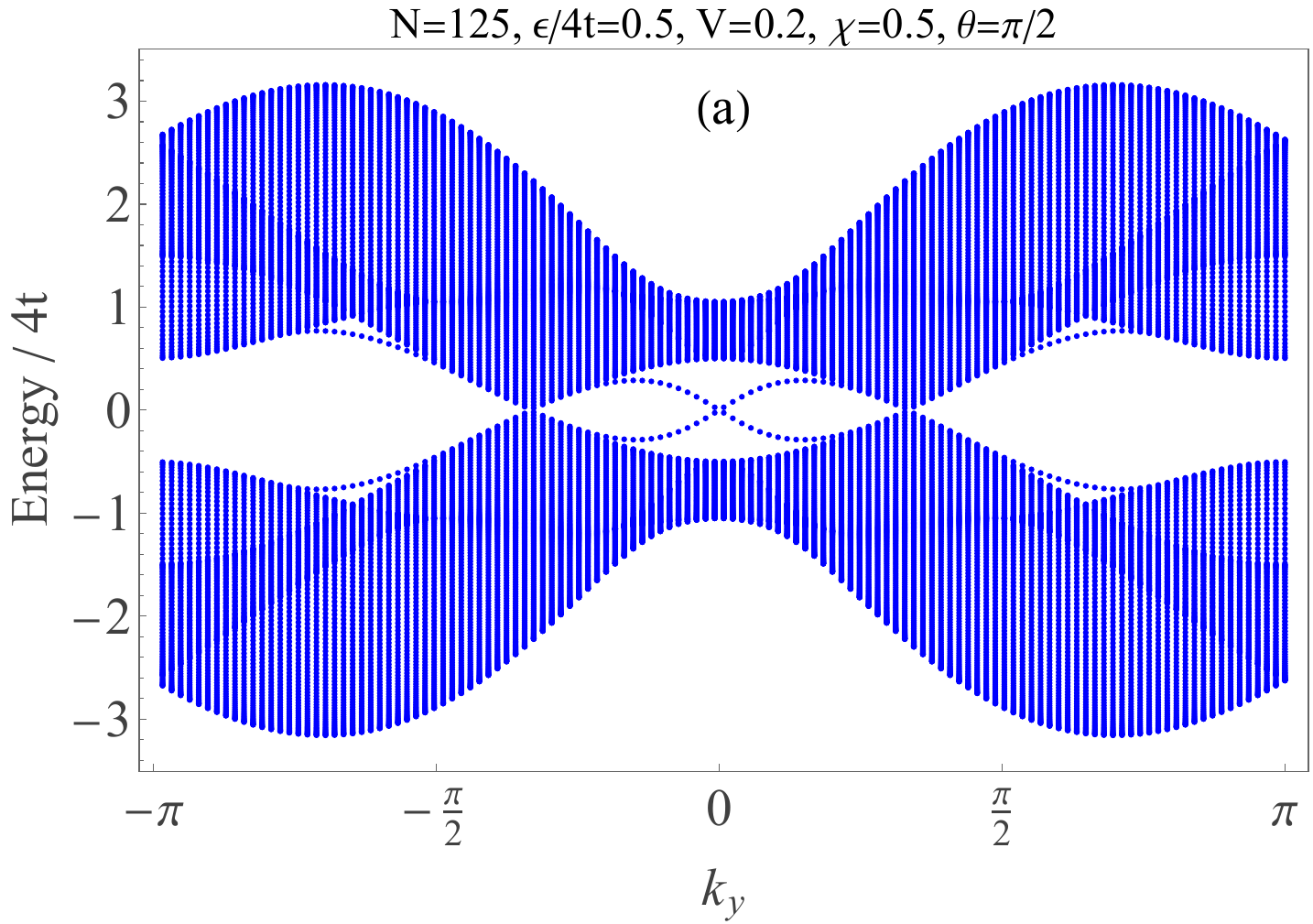}
\vspace{0.2cm}
\includegraphics[width=0.82\columnwidth]{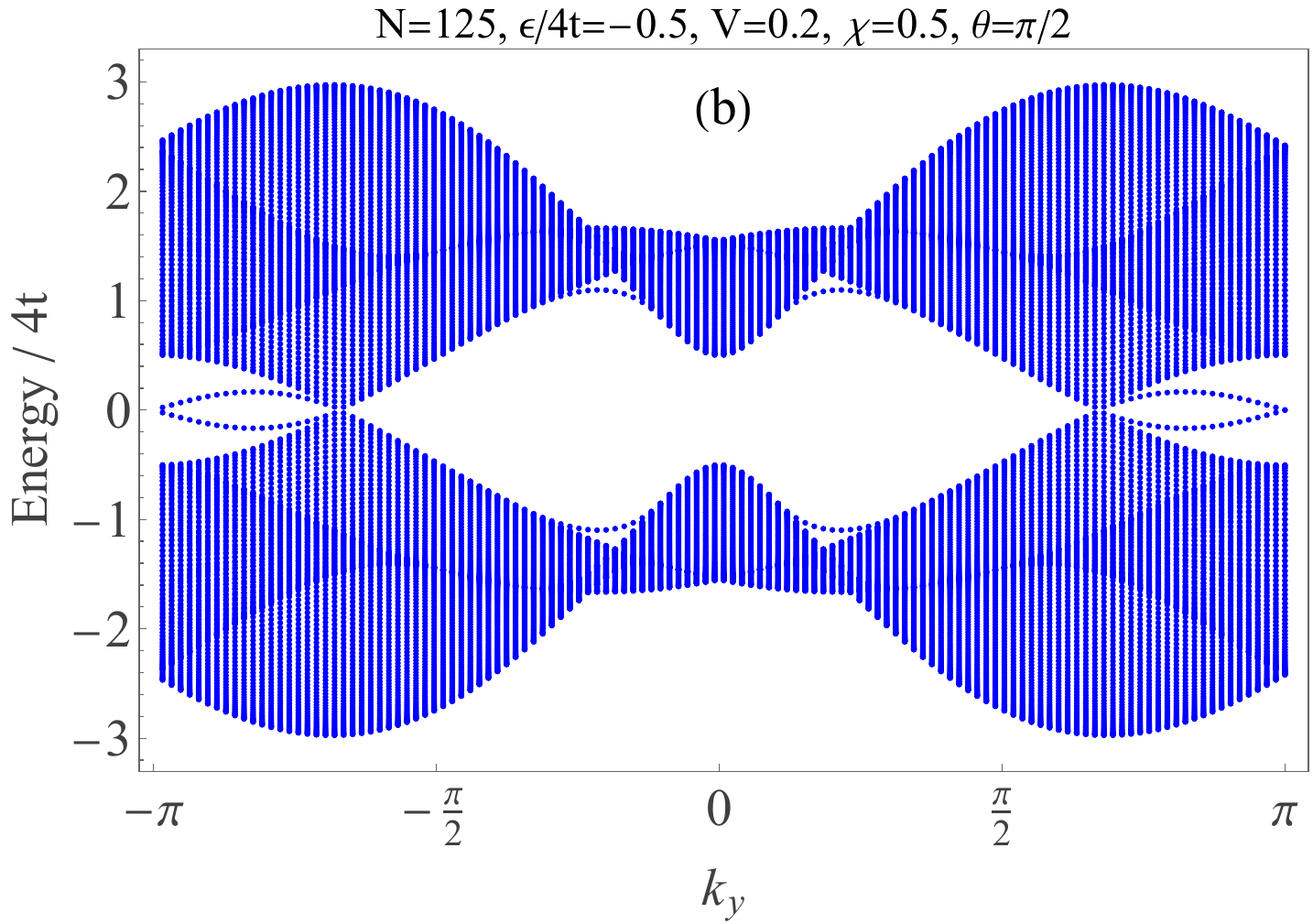}
\caption{(Color online) Normalized energy spectra of eigenvalues of the $\theta = \pi/2$ phase as a function of $k_y$ for a square lattice of $N = 125$ sites under cylindrical boundary conditions and fixed $\chi/t = 0.5$.~(a) $\epsilon/4t=0.25$,~(b) $\epsilon/4t=-0.25$. The Dirac points survive in the interacting case in both cases.  For $\epsilon/4t>0$ a zero-energy mode appears at $k_y=0$. For $\epsilon/4t<0$,  zero-energy modes appear for $k_y=\pm\pi$ (see text). These modes ensure the non-trivial topological aspect of this phase.}
\label{fig7}
\end{figure}

The Berry curvature in this phase is shown in Fig.~\ref{fig6}. It is non-trivial along the Brillouin zone, but when it is integrated to obtain the Chern number, it vanishes due to cancellations. This is a consequence of a mirror symmetry of the problem since the complete Hamiltonian is invariant under interchange of $k_x \iff k_y$. This mirror symmetry that holds for any $\theta$ is responsible for the trivial Chern number in the gapped phases for $\theta \ne \pi/2$.

Fig.~\ref{fig7} shows the normalized energy spectrum of the eigenvalues of the phase with $\theta=\pi/2$ for a system with cylindrical boundary conditions, i.e., with open boundary conditions in the $x$-direction and periodic boundary conditions in the $y$-direction. The energy spectra are obtained for two fixed values of the ratio $\epsilon/4t$, as shown in Fig.~\ref{fig7}. The zero-energy modes of the non-interacting problem that were protected by the chiral symmetry, now become dispersive. There are two propagating modes of opposite chiralities at the edges of the cylinder.

Although the interacting case with $\theta=\pi/2$ presents a trivial Chern number, its topological properties resemble those of valley-Hall systems~\cite{valley}, that is, two Dirac points, related by the $k_x \iff k_y$ symmetry, carrying exactly opposite-sign Berry curvatures and zero net Chern number. There is no anomalous Hall effect in this system. 

Note that the special points at wave-vectors  $k_y=0$ and $k_y=\pm \pi$, for positive and negative values of $\epsilon/4t$ ($|\epsilon/4t|<1.0)$, remain at zero-energy, as shown in Fig.~\ref{fig7}~(a) and Fig.~\ref{fig7}~(b), respectively. They are protected by the inversion symmetry of the Hamiltonian at $\theta=\pi/2$. This symmetry arises from the operation $P \tilde{\mathcal{H}}(-\mathbf{k},\pi/2) P^{-1}=\tilde{\mathcal{H}}(\mathbf{k},\pi/2)$ with the unitary operator satisfying $P^2=1$ with $P=\sigma^z$. For $\theta=\pi/2$ this symmetry survives in the presence of the interaction, unlike chiral symmetry. It is also a symmetry of the cylinder, specifically at $k_y=0$ and $k_y \pm \pi$ the only two momenta for which $k_y=-k_y$.

In order to fully characterize this inversion symmetry, we introduce  a four-point product that plays the role of a topological invariant. Starting from the vector $\mathbf{d}(k_x, k_y)$, we define numbers, $s_0=\mathbf{d}(0, 0)=d_z(0, 0)$, $ s_X=\mathbf{d}(\pi, 0)$, $s_Y=\mathbf{d}(0, \pi)$, and $ s_{\pi}=\mathbf{d}(\pi,\pi)$. The four-point invariant is given by,
\begin{equation}
\Gamma=s_0 s_X s_Y s_{\pi}=\epsilon^2[\epsilon^2-(4t)^2].
\end{equation}

Since $\epsilon^2 \ge 0$, we obtain sign~($\Gamma$) = sign~($\nu$), with $\nu=$ sign~($s_0 s_{\pi}$) = sign~[$\epsilon^2-(4t)^2]$ that changes only at the merging of the Dirac points, i.e., at $\epsilon=4t$. Grouping the four-point product as $(s_0 s_X)\cdot(s_Y s_\pi)$, each factor is exactly the one-dimensional inversion-parity criterion for one of the two $k_y$-slices ($k_y=0,\pi$). Therefore,
\begin{equation}
Z_2(k_y{=}0) = \mathrm{sign}(s_0\, s_X)~, \ \ \  Z_2(k_y{=}\pi) = \mathrm{sign}(s_Y\, s_\pi).
\end{equation}

Within the semi-metal region $|\varepsilon/4t|<1.0$, the two ``outer'' masses never change sign,
\begin{equation}
s_0 = \varepsilon - 4t < 0 \ \ \text{and} \ \ s_\pi = \varepsilon + 4t > 0 \ \ \text{for all } |\varepsilon/4t|<1.
\end{equation}

Since $s_X=s_Y=\varepsilon$, this fixes each slice invariant in terms of $\mathrm{sign}~(\varepsilon)$,
\begin{align}
Z_2(k_y{=}0) = \mathrm{sign}~(s_0)\,\mathrm{sign}~(\varepsilon) = -\,\mathrm{sign}~(\varepsilon), \nonumber\\
Z_2(k_y{=}\pi) = \mathrm{sign}~(\varepsilon)\,\mathrm{sign}~(s_\pi) = +\,\mathrm{sign}~(\varepsilon).
\end{align}

These are exact opposites of one another, for any $\varepsilon \neq 0$. Then, whenever the bulk is a semi-metal, \emph{exactly one} of the two slices is non-trivial, never both and never neither,  which one being determined purely by the sign of $\varepsilon$.

%%%%%%%%%%%%%%%%%%%%%%%%%%%%%%%%%%%%%%%%%%%%%%%%%%%%%%%%%%%%%%%%%%%%%%%%%%%%%%%
\section{The $\theta=0$ phase}\label{topological_prop_zero_phase}
%%%%%%%%%%%%%%%%%%%%%%%%%%%%%%%%%%%%%%%%%%%%%%%%%%%%%%%%%%%%%%%%%%%%%%%%%%%%%%

The phase with $\theta=0$ preserves the time reversal symmetry, but breaks the inversion symmetry of the non-interacting model. It is a gapped phase with a zero Cherm number guaranteed by the mirror symmetry pointed out before.  At half-filling this is a trivial insulator, with no edge states that we identify as an {\it excitonic insulator}. 
%%%%%%%%%%%%%%%%%%%%%%%%%%%%%%%%%%%%%%%%%%%%%%%%%%%%%%%%%%%%%%%%%%%%%%%%%%%%%%%%%%%%%%%%%%%%%%%%%%%%%%%%%%%%%%%%%%%%%%%%%%%
\section{Loop currents and the magnetic moment induced in the triangular plaquettes}\label{loop_current_and_mag_moments}
%%%%%%%%%%%%%%%%%%%%%%%%%%%%%%%%%%%%%%%%%%%%%%%%%%%%%%%%%%%%%%%%%%%%%%%%%%%%%%%%%%%%%%%%%%%%%%%%%%%%%%%%%%%%%%%%%%%%%%%%%%%

In order to study and fully characterize the different $\theta$-phases of our model, we need to investigate the possible emergence of charge currents flowing on the bonds of the lattice  in Fig.~\ref{fig1}. This would establish the existence of a flux phase in the system, since these currents give rise to magnetic moments in the triangular plaquettes. Here, we take fixed values for $\chi$ and $\theta$; the self-consistent calculation will be presented in the next section. We will show that bond charge currents emerge for a generic finite phase $\theta$, but vanish identically at $\theta=0,$ or $\theta=\pm \pi/2$. The latter reduces to a pure orbital current that transports no charge.

%%%%%%%%%%%%%%%%%%%%%%%%%%%%%%%%%%%%%%%%%%%
\subsection{Bond-current operator}
%%%%%%%%%%%%%%%%%%%%%%%%%%%%%%%%%%%%%%%%%%

Using the basis $\psi_i=(c_i,p_i)^T$, the mean-field Hamiltonian of Eq.~(\ref{Pauli3}) can be written in real space as follows,
\begin{equation}
\tilde H=\sum_{i}\Big[\psi^\dagger_{i}h_0\psi_{ i}+\sum_{\boldsymbol\delta}\big(\psi^\dagger_{ i}h_{\boldsymbol\delta}\psi_{ i+\boldsymbol\delta}+{\rm h.c.}\big)\Big].
\label{eq:Hreal}
\end{equation}
We denote by $j=i+\boldsymbol\delta$ the site satisfying $\mathbf r_j=\mathbf r_i+\boldsymbol\delta$, where $\boldsymbol\delta\in\{\hat{\mathbf x},\hat{\mathbf y}, \hat{\mathbf x}+\hat{\mathbf y}\}$ runs over the bonds of Fig.~\ref{fig1},
$h_0=\epsilon\,\sigma_z$, and the $2\times2$ hopping blocks are given by,
\begin{align}
h_{\hat{\mathbf x}}=h_{\hat{\mathbf y}}=
\begin{pmatrix}
-t & V-\chi e^{i\theta}\\[2pt]
-V-\chi e^{i\theta} & t
\end{pmatrix},\qquad \nonumber 
\\h_{\hat{\mathbf x}+\hat{\mathbf y}}=
\begin{pmatrix}
0 & V_d-\tilde\chi e^{-i\theta}\\[2pt]
-V_d-\tilde\chi e^{-i\theta} & 0
\end{pmatrix},
\label{eq:hblocks}
\end{align}
with $V_d=\sqrt2\,V$ and $\tilde\chi=\sqrt2\,\chi$. 

One can verify that $h_0+\sum_{\boldsymbol\delta}(h_{\boldsymbol\delta}e^{i\mathbf k\cdot\boldsymbol\delta} +{\rm h.c.})=\mathbf d(\mathbf k)\cdot\boldsymbol\sigma$ with $\mathbf d=(\gamma,-V,E)$ of Eqs.~(\ref{bands}),~(\ref{vk}) and~(\ref{gamma_complete}). The four entries of
$h_{\boldsymbol\delta}$ are the four channels connecting
sites $i$ and $j=i+\boldsymbol\delta$: the intra-orbital channels $c_i\leftrightarrow c_j$ and $p_i\leftrightarrow p_j$, and the two inter-orbital channels $c_i\leftrightarrow p_j$ and $p_i\leftrightarrow c_j$.
The two inter-orbital channels have different amplitudes, and the charge current on a bond is the sum of all four.

The current operator follows from a Peierls phase (see also Appendix~\ref{app1}),
$h_{\boldsymbol\delta}\to h_{\boldsymbol\delta}e^{i\varphi_{\boldsymbol\delta}}$,
\begin{equation}
\hat J_{\boldsymbol\delta}=\frac{\partial\tilde H}{\partial\varphi_{\boldsymbol\delta}}\bigg|_{\varphi=0}
=i\sum_{i}\big(\psi^\dagger_{i}h_{\boldsymbol\delta}
\psi_{i+\boldsymbol\delta}-{\rm h.c.}\big),
\label{eq:Jop}
\end{equation}
which measures the particle current from $i$ to $i+\boldsymbol\delta$ (in units $e=\hbar=1$; the physical current is $e/\hbar$ times the result). 

At $T=0$ and half-filling the lower band $\omega_-=-|\mathbf d|$ is filled, and by the Hellmann--Feynman theorem~\cite{Feynman} the current per bond is,
\begin{align}
I_{\boldsymbol\delta}=\frac{\partial E_0}{\partial\varphi_{\boldsymbol\delta}}, \ \ \text{where} \
E_0=-\frac{1}{N}\sum_{\textbf{k}}\,|\mathbf d(\mathbf k)|,\nonumber
\\
\ \ \Longrightarrow \ \
I_{\boldsymbol\delta}=-\frac{1}{N}\sum_{\textbf{k}}\,
\hat{\mathbf d}\cdot\frac{\partial\mathbf d}{\partial\varphi_{\boldsymbol\delta}},
\label{eq:HF}
\end{align}
with $\hat{\mathbf d}=\mathbf d/|\mathbf d|$. Explicitly,
\begin{align}\label{I_currents}
I_x=&\frac{1}{N}\sum_{\textbf{k}}\Big[-2t\sin k_x\,\hat d_z+2V\cos k_x\,\hat d_y\nonumber \\&-2\chi\sin(k_x+\theta)\,\hat d_x\Big],\nonumber
\\ \nonumber
\\
I_y&=I_x\big|_{k_x\to k_y}, \ \text{and}\nonumber
\\ \nonumber
\\
I_d&=\frac{1}{N}\sum_{\textbf{k}}\Big[2V_d\cos(k_x+k_y)\,\hat d_y\nonumber
\\&-2\tilde\chi\sin(k_x+k_y-\theta)\,\hat d_x\Big].
\end{align}

The first term of Eq.~(\ref{I_currents}) is the intra-orbital contribution ($c\to c$ plus $p\to p$); the remaining two terms are the sum of the two inter-orbital channels.   In Appendix~\ref{app2}, we give an alternative derivation.

We can also define an orbital current $J^{\rm orb}_{\boldsymbol\delta}$
that describes the net rate at which electrons crossing a $\boldsymbol\delta$ bond, in either direction, are transferred from $c$ to $p$ orbitals. It is odd under time reversal, which interchanges $c\to p$ and $p\to c$ processes, but it transports no charge. 

As shown in Appendix~\ref{app3}, we get, 
\begin{align}\label{eq:J_orb}
J^{\rm orb}_x&=\frac{1}{N}\sum_{\textbf{k}}\Big[2V\sin k_x\,\hat d_x-2\chi\cos(k_x+\theta)\,\hat d_y\Big],\nonumber
\\ \nonumber
\\ 
J^{\rm orb}_d&=\frac{1}{N}\sum_{\textbf{k}}\Big[2V_d\sin(k_x+k_y)\,\hat d_x\nonumber
\\&-2\tilde\chi\cos(k_x+k_y-\theta)\,\hat d_y\Big].
\end{align}
and $J^{\rm orb}_y=J^{\rm orb}_x|_{k_x\to k_y}$. Since the orbital occupation $\langle n^c_{i}\rangle$ is stationary and the intra-orbital currents are divergence free, the conversion rates on the three bonds of a site must balance,
\begin{equation}
J^{\rm orb}_x+J^{\rm orb}_y+J^{\rm orb}_d=0 .
\label{eq:orbsum}
\end{equation}

Electrons therefore change orbital in one sense on the $x$- and $y$-bonds and in the opposite sense on the diagonal bonds: the orbital current is a steady cycle of orbital conversion around the triangular plaquettes, which can exist without any circulation of charge.

%%%%%%%%%%%%%%%%%%%%%%%%%%%%%%%%%%%%%%%%%%%%%%%
\subsection{Constraints on the bond currents}
%%%%%%%%%%%%%%%%%%%%%%%%%%%%%%%%%%%%%%%%%%%%%%

Before we calculate numerically the magnetic moment of the triangular plaquettes, let us discuss the constraints imposed by symmetry  that the system must satisfy.

\emph{Current conservation.} Using Eqs.~(\ref{I_currents}), one can obtain $I_x+I_d=-\sum\hat{\mathbf d}\cdot\partial_{k_x}\mathbf d =-\sum\partial_{k_x}|\mathbf d|=0$, and likewise $I_y+I_d=0$. This is the consequence of Bloch's theorem for our model: there is no net current through any line of the lattice. It does not force the bond currents to vanish, but it fixes their pattern,
\begin{equation}
I_x=I_y=-I_d\equiv I ,
\label{eq:pattern}
\end{equation}
i.e., the currents circulate around the triangular plaquettes, according to Fig.~\ref{fig1}.

\emph{Time reversal ($\mathcal T$).} Under $\mathcal T$, $\theta\to-\theta$. Using $E(-\mathbf k)=E(\mathbf k)$, $V(-\mathbf k)=-V(\mathbf k)$ and $\gamma(-\mathbf k,-\theta)=\gamma(\mathbf k,\theta)$ in Eqs.~(\ref{I_currents}) one finds $I_{\boldsymbol\delta}(-\theta)=-I_{\boldsymbol\delta}(\theta)$; the currents vanish at $\theta=0$, where $\mathcal T$ is preserved.

The same holds for $\chi=0$, independently of $\theta$. The non-interacting Hamiltonian $\mathcal{H}_0$, Eq.~(\ref{h0}), exhibits only real amplitudes in real space ($\epsilon$, $t$ and the real, antisymmetric hybridization $V_{ij}$), so its ground state can be chosen real and every channel current $-2\,\mathrm{Im}[\tau\langle a_i^\dagger b_j\rangle]$ vanishes identically, including near the edges of the cylinder. Equivalently, in Eqs.~(\ref{I_currents}) and (\ref{eq:J_orb}) the surviving terms are odd under $\mathbf{k}\to-\mathbf{k}$. The antisymmetric hybridization is responsible for the band topology of Sec.~\ref{non_int_case}, but it carries neither charge nor orbital currents. All currents and plaquette moments are therefore generated by the presence of the order parameter $\chi$, and vanish as $\chi\to 0$.

\emph{Inversion.} The site inversion $\mathcal P$:
$i\to-i$, $c\to c$, $p\to-p$ (the $p$ orbital is odd)
satisfies
\begin{equation}
\sigma_z\,\tilde H(\mathbf k,\theta)\,\sigma_z=\tilde H(-\mathbf k,\pi-\theta)~.
\label{eq:Pmap}
\end{equation}

So it maps the flux phase with phase $\theta$ onto the one with phase $\pi-\theta$. Geometrically, $\mathcal P$ reverses every arrow of Fig.~\ref{fig1}, which changes $\theta\to-\theta$, while the sign change of $p$ adds $\pi$.

A bond current is odd under $\mathcal P$, hence $I_{\boldsymbol\delta}(\pi-\theta)=-I_{\boldsymbol\delta}(\theta)$, while
the orbital current is even, $J^{\rm orb}_{\boldsymbol\delta}(\pi-\theta)=J^{\rm orb}_{\boldsymbol\delta}(\theta)$.
The phase $\theta=\pi/2$ is the fixed point of $\mathcal P$: there $\gamma(-\mathbf k)=-\gamma(\mathbf k)$, Eq.~(\ref{gamma_pi_over_2}), and the state is inversion symmetric, $\sigma_z\tilde H(\mathbf k,\pi/2)\sigma_z= \tilde H(-\mathbf k,\pi/2)$, which is the symmetry that protects the Dirac points (Sec.~\ref{int_case}). 

Consequently,
\begin{equation}
I_x=I_y=I_d=0 \ \ \ \text{at }\theta=\pi/2 ,
\label{eq:zero}
\end{equation}
as can also be checked directly.

Within the present two-orbital mean-field Hamiltonian, non-zero charge bond currents occur only away from the $\mathcal T$-invariant and the specified $site \  inversion$-invariant phase points. At $\theta=\pi/2$ all net bond charge currents vanish by inversion, even though a channel-antisymmetric inter-orbital expectation may remain finite.

%%%%%%%%%%%%%%%%%%%%%%%%%%%%%%%%%%%%%%%%%%%%%%%%%%%%%%%%%%%%%%%
\subsection{Magnetic moment of the triangular plaquettes}
%%%%%%%%%%%%%%%%%%%%%%%%%%%%%%%%%%%%%%%%%%%%%%%%%%%%%%%%%%%%%%%

The physical quantity that may give rise to a non-zero magnetic moment in our two-orbital model is a current circulating around a triangle, as in Fig.~\ref{fig1}. This current will be intrinsically related to the magnetic moment, as discussed below. For the triangle $\triangle^{(+)}$ with vertices $i\to i+\hat{\mathbf x}\to i+\hat{\mathbf x}+\hat{\mathbf y} \to i$ (counterclockwise) the circulating (loop) current is given by,
\begin{equation}
I_{\rm loop}=\frac13\left(I_x+I_y-I_d\right)=I ,
\label{eq:Iloop}
\end{equation}
where the last equality follows from Eq.~(\ref{eq:pattern}). 

The magnetic moment ($\mu_z$) is defined as
\begin{equation}
\mu_z^{(+)}=\frac{e}{\hbar}\,I_{\rm loop}\,A_\triangle \end{equation}
where,
$A_\triangle=\frac{a^2}{2}$. In physical units,
\begin{equation}
\frac{\mu_z^{(+)}}{\mu_B}=\frac{m a^2}{\hbar^2}\,I_{\rm loop},
\label{eq:mu}
\end{equation}
with $I_{\rm loop}$ in energy units. For $a=3.8$~\AA\ (a typical cuprate
in-plane lattice constant), $\hbar^2/ma^2=0.528$~eV. The adjacent triangle $\triangle^{(-)}$ of the unit cell is traversed in the opposite sense, so $\mu_z^{(-)}=-\mu_z^{(+)}$ and the net moment per unit cell vanishes, as required for a state that breaks time reversal locally without a bulk ferromagnetic moment. 

%%%%%%%%%%%%%%%%%%%%%%%%%%%%%%%%%
\subsection{Numerical results}
%%%%%%%%%%%%%%%%%%%%%%%%%%%%%%%%%

Next, we consider standard values for the parameters of the model to calculate the circulating current and, consequently, the magnitude of the magnetic moments that may appear in the system. We take $\epsilon/t=3$, $V/t=0.1$ and $\chi/t=0.1$, and evaluate Eqs.~(\ref{I_currents}) and~(\ref{eq:J_orb}) on a $400\times400$ grid. For $\theta=\pi/3$ (generic value different from $\theta = 0$ and $\theta = \pm \pi/2$) we obtain
\begin{equation}
I_x=I_y=-I_d=9.79\times10^{-3}\,t ,
\label{eq:num1}
\end{equation}
which satisfies the relation in Eq.~(\ref{eq:pattern}). 

The intra-orbital channels contribute with $1.66\times10^{-3}\,t$ to $I_x$ and the two inter-orbital channels $-0.86\times10^{-3}\,t$ and $8.98\times10^{-3}\,t$.
With $t=1$~eV this is a current $eI/\hbar\approx2.4~\mu$A per bond, and using Eq.~(\ref{eq:mu}) yields
\begin{equation}
\mu_z^{(+)}=-\mu_z^{(-)}=0.0185\,\mu_B \quad\text{per triangle}.
\label{eq:num2}
\end{equation}
For $\theta=\pi/2$ all bond currents and moments vanish, while the orbital current remains finite, $J^{\rm orb}_x=J^{\rm orb}_y=-1.19\times10^{-2}\,t$ and $J^{\rm orb}_d=+2.38\times10^{-2}\,t$, satisfying
Eq.~(\ref{eq:orbsum}).
%%%%%%%%%%%%%%%%%%%%%%%%%%%%%%%%%%%%%%%%%%%%%%%%
\begin{figure}[t]
\centering
\includegraphics[width=\linewidth]{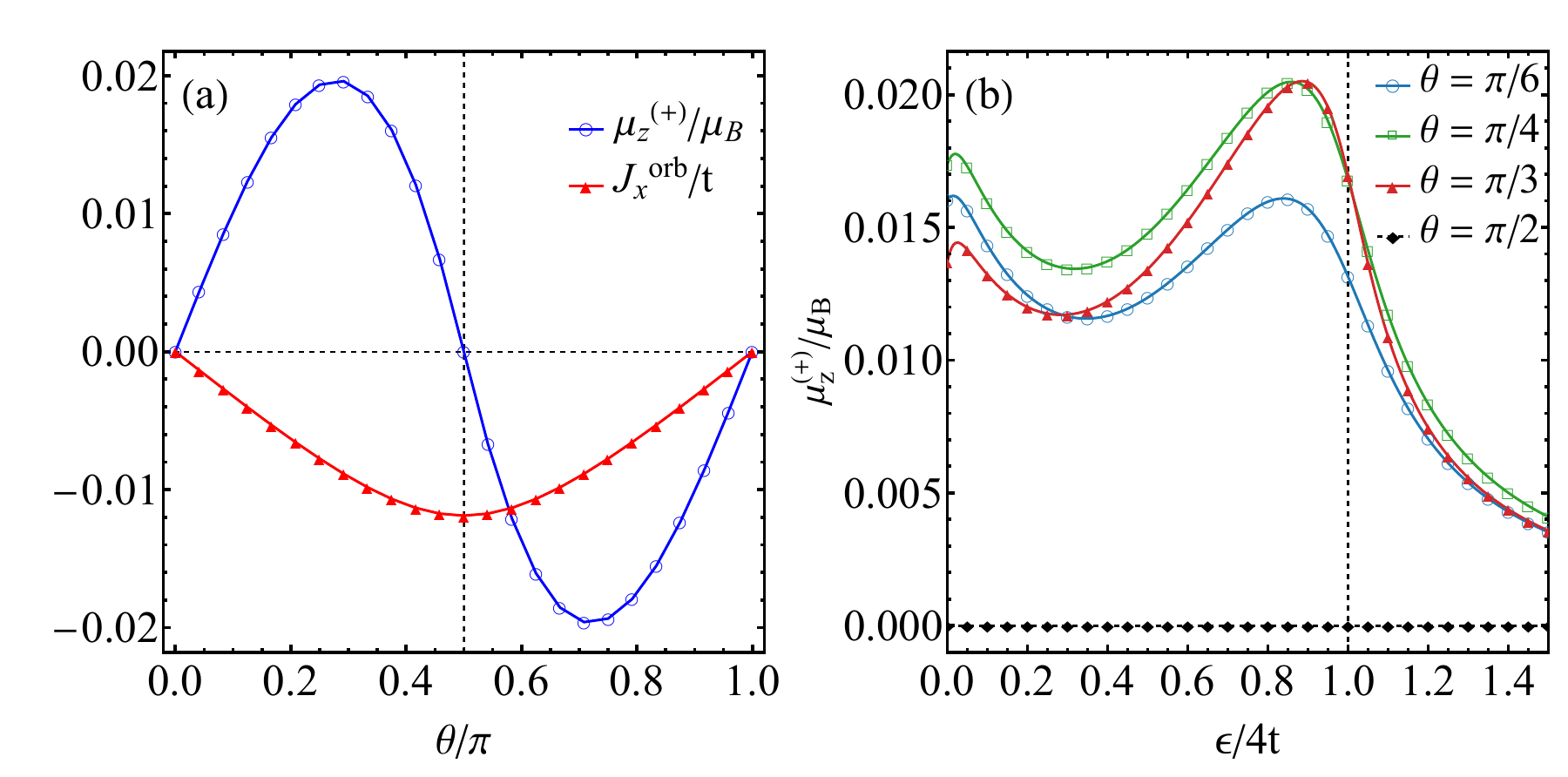}
\caption{(Color online) (a) Magnetic moment of the triangle (blue empty circle) and orbital current on the $x$-bond (red filled triangle) as functions of $\theta/\pi$, for $\epsilon/t=3.0$, $V/t=\chi/t=0.1$ with $t=1.0$~eV and $a=3.8$~\AA. For $\theta=\pi/2$ the magnetic moment  vanishes identically (dashed vertical line).  It is odd with respect to $\theta = \pi/2$ and changes sign exactly at $\theta = \pi/2$, while the orbital current ($x$-bond) is symmetric with respect to $\theta = \pi/2$.~(b) Magnetic moment as a function of $\epsilon/4t$ for the same parameters and several values of  $\theta$. }
\label{fig8}
\end{figure}
%%%%%%%%%%%%%%%%%%%%%%%%%%%%%%%%%%%%%%%%%%%%%%%%

Fig.~\ref{fig8}~(a) shows the magnetic moment $\mu_z^{(+)}$ and $J^{\rm orb}_x$ as functions of $\theta$ (in units of $\pi$). Note that this moment is odd with respect to $\theta/\pi = 0.5$ ($\theta=\pi/2$), while the orbital current is symmetric. Moreover, the magnetic moment reaches the maximum value of $\mu_z^{(+)}\simeq0.020\,\mu_B$ near $\theta / \pi\simeq0.28$, and changes sign at $\theta=\pi/2$, where the orbital current is largest (in modulus). Fig.~\ref{fig8}~(b) shows the magnetic moment as a function of the ratio $\epsilon/4t$ for several values of $\theta$ for fixed non-zero $\chi$. The magnitude of the magnetic moment, $\sim10^{-2}\,\mu_B$, is small and comparable to the values reported by neutron scattering in loop-current candidates~\cite{Bourges2011,Bourges2022}.

%%%%%%%%%%%%%%%%%%%%%%%%
\subsection{Symmetries}
%%%%%%%%%%%%%%%%%%%%%%%%%%

\begin{figure}[t]
\centering
\includegraphics[width=\linewidth]{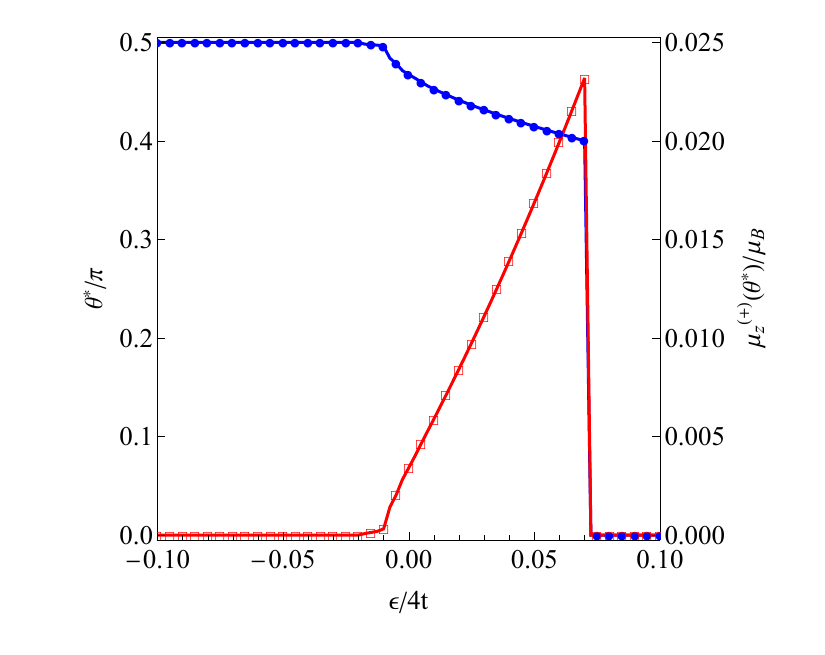}
\caption{(Color online) The phase $\theta^*$ (blue filled circles) minimizing the ground-state energy, and magnetic moment  of the triangle $\triangle^{(+)}$ at $\theta^*$ (red empty squares), as functions of $\epsilon/4t$ at fixed $\chi$. The parameters are the same of Fig.~\ref{fig4}. Magnetic moments are obtained for $t=1.0$~eV and $a=3.8$~\AA. Charge loop currents and magnetic moments emerge for $-0.01125 < \epsilon/4t < 0.0725$, where the inversion symmetry is spontaneously broken.}
\label{fig9}
\end{figure}

Notice that which phase is realized in the model is decided by the energy of the system. For fixed $\chi$, the $\theta$-dependent part of the ground-state energy is $E_0(\theta)$ of Eq.~(\ref{eq:HF}). For the parameters of Fig.~\ref{fig4}, ($\chi/t=1.0$, $V/t=0.5$),  the minima $\theta^*$ and the magnetic moment as a function of $\epsilon/4t$ are shown in Fig.~\ref{fig9}. Notice the continuous transition at $\epsilon_1/4t=-0.01125$, where  inversion symmetry is spontaneously broken,  and that at $\epsilon_2/4t=0.0725$, which is first order. 
Charge loop currents and magnetic moments therefore exist only in the region $\epsilon_1< \epsilon <\epsilon_2$, where $\mathcal P$ and $\mathcal T$ symmetries are broken, as shown in Fig.~\ref{fig9}. The magnetic moment grows from zero to $\simeq0.023\,\mu_B$ before the discontinuous transition. The  calculation of the next section will determine how these regions evolve when $\chi$ is obtained self-consistently.
%%%%%%%%%%%%%%%%%%%%%%%%%%%%%%%%%%%%%%%%%%%%%%%%
%%%%%%%%%%%%%%%%%%%%%%%%%%%%%%%%%%%%%%%%%%%%%%%%

The phase diagrams we obtain consist of three distinct regions: (i) for $\epsilon<\epsilon_1$, an inversion-symmetric Dirac semi-metal with $\theta=\pi/2$, which breaks time reversal only through orbital currents and has no charge currents or plaquette magnetic moments; (ii) for $\epsilon_1<\epsilon<\epsilon_2$, a topologically trivial insulator ($V \ne 0$), with $\theta^*=\pi/2\mp\delta$, charge loop currents and staggered plaquette magnetic moments; (iii) for $\epsilon>\epsilon_2$, a topologically trivial excitonic insulator with $\theta=0$ that preserves time reversal. At $\epsilon_1$ the gap at the Dirac points and the plaquette magnetic moments appear together and grow continuously from zero, so this is a single transition at which the system loses its band topology and develops charge loop currents. In this model, charge loop currents and a nontrivial band topology exclude each other. 

The symmetry properties of the model in each phase are summarized in Table~\ref{ts},
%%%%%%%%%%%%%%%%%%%%%%%%%%%%%%%%%%%
\begin{table}[h]
\centering
\begin{tabular}{ccccccc}
\toprule
Phase & $C_2$ ($=\mathcal P$) & $M_d$ & $M_{d'}$ & $\mathcal T$  &  &Phase \\
\hline
$\theta=0$ & $\times$ & \checkmark & $\times$ & \checkmark& & Excitonic\\
$\theta=\pi/2$ & \checkmark & \checkmark & \checkmark & $\times$ & &Orbital current\\
$\theta=\pi/4$ (generic $\theta$) & $\times$ & \checkmark & $\times$ & $\times$ & & Flux phase \\
\hline
\end{tabular}
\caption{Symmetries and properties of the $\theta$-phases. Translation symmetry is preserved in all the phases and the scattering wave-vector is $\mathbf{q}=0$.}
\label{ts}
\end{table}
%%%%%%%%%%%%%%%%%%%%%%%%%%%%%%%%%%%
where: 
\begin{itemize}
\item $C_2$, the in-plane inversion (with $p\to-p$);
\item the mirror $M_d$ across the line $x=y$, along the diagonal bonds, which maps $k_x\leftrightarrow k_y$ and leaves the orbitals unchanged;
\item the mirror $M_{d'}=C_2M_d$, across the other diagonal.
\item $\mathcal T$, the time reversal symmetry.
\end{itemize}

%%%%%%%%%%%%%%%%%%%%%%%%%%%%%%%%%%%%%%
\subsection{Toroidal (anapole) moment}
%%%%%%%%%%%%%%%%%%%%%%%%%%%%%%%%%%%%%%%

The phase with generic $\theta$ breaks $\mathcal P$ and $\mathcal T$ but keeps $M_d$. This is the symmetry of a toroidal moment, a polar vector odd under both $\mathcal P$ and $\mathcal T$, lying along the mirror line. With the moments $\pm\mu\hat z$ at the centres $\mathbf{R}+(\frac23,\frac13)a$ of $\triangle^{(+)}$ and $\mathbf{R}+(\frac13,\frac23)a$ of $\triangle^{(-)}$,
\begin{equation}
\mathbf{\tau}=\frac12\sum_{\rm cell}\mathbf r\times\mathbf m
=\frac{\mu a}{2}\Big[\big(\tfrac13,-\tfrac23\big)-\big(\tfrac23,-\tfrac13\big)\Big]=-\frac{\mu a}{6}\,(1,1),
\label{eq:tau}
\end{equation}
independent of the choice of origin because the cell carries no net moment. The toroidal moment is the same in every cell: the generic-$\theta$ phase is ferrotoroidal. This is the same type of order as the $\Theta_{II}$ loop-current phase proposed for the cuprates~\cite{Simon2002,Varma2006,VarmaNice}, which is characterized by an anapole moment and by staggered intra-cell moments with no net magnetization, and which has been sought with polarized neutron diffraction~\cite{Fauque2006}.

The $\theta=\pi/2$ state preserves inversion symmetry, so it has no toroidal moment; this matches its having orbital currents but no charge loop currents. In the self-consistent results (Sec.~\ref{self_consistent_solution}) the toroidal order exists only in the window $\epsilon_1<\epsilon<\epsilon_2$.

Finally, we point out that the loop current phase survives even at $V=0$. In this case there is no gap protection at $V=0$. The vector $\mathbf{d}=(\gamma,0,E)$ has no $\sigma_y$ component and $\{\sigma_y,\mathcal{H}\}=0$ for every $\theta$. This chiral symmetry protects band crossing wherever $\gamma=0$ and $E=0$. So the statement that the charge-current phase is a gapped, trivial insulator relies on $V \ne 0$. At $V = 0$ that phase can be a semi-metal with chirally protected nodes, while still carrying loop currents.

The self-consistent solution of the next section may change the threshold values $\epsilon_1$ and $\epsilon_2$ delimiting the different phases, but not the general conclusions above, which follow from symmetry arguments only.

%%%%%%%%%%%%%%%%%%%%%%%%%%%%%%%%%%%%%%%%%%%%%%%%%%%%%%%%%%%%%%%%%%
\section{Self-consistent solution}\label{self_consistent_solution}
%%%%%%%%%%%%%%%%%%%%%%%%%%%%%%%%%%%%%%%%%%%%%%%%%%%%%%%%%%%%%%%%%%%%%%%%%%%

So far, all discussions  concerning the orbital, excitonic and flux phases were directly associated to the symmetry aspects of the Hamiltonian, Eq.~(\ref{htot}),  and for {\it fixed} values of the order parameter. Besides, until now,  we analyzed only the properties of the ground state of the system. However, since we use a mean-field approach to decouple the interactions and define an order parameter, a complete self-consistent calculation is required.  This allows to fully characterize the ground state, as well as the finite temperature phase diagrams of the system as functions of the several parameters of the model, and doping. The self-consistent numerical results confirm the  results of the previous sections, in agreement with the symmetry constraints. However, the windows in the space of parameters  where the different phases appear are significantly modified. 

Therefore, from now on, we discuss the self-consistent numerical results. After the mean-field decoupling, the mean-field free energy per site can be written as~\cite{Lopes2021,Lopes2023}
\begin{equation}
\mathcal{F} = -\frac{T}{N}\sum_{\bf{k}}\ln\left[1+e^{-\beta(-\mu\pm|\mathbf{d}(\mathbf{k},\chi,\theta)|)}\right]+\frac{\chi^2}{U}+\mu n_{\mathrm{tot}}\,,
\label{eq:F}
\end{equation}
where $\mathbf{d}(\mathbf{k},\chi,\theta)$ is the dispersion relation, $\beta = 1/(k_B T)$, $T$ is the absolute temperature, and $k_\text{B}$ is the Boltzmann constant. The inclusion of the chemical potential, $\mu$, ensures that $\partial \mathcal{F}/\partial\mu=0$, is a stable solution.

At half-filling and zero-temperature, we minimize the free energy density, Eq.~(\ref{eq:F}), with respect to $\chi$ and $\theta$ in order to obtain the ground state phase diagram of the model. Writing $\gamma=\chi\,g(\bk,\theta)$, with $g=-2[\cos(k_x+\theta)+\cos(k_y+\theta)+\sqrt2\cos(k_x+k_y-\theta)]$, the minimization, i.e., $\partial \mathcal{F}/\partial\chi=0$, gives the following gap equation,
\begin{equation}
\frac{2}{U}=\frac{1}{N}
\sum_{\mathbf{k}}\frac{g(\mathbf{k},\theta)^2}{\sqrt{\chi^2g(\mathbf{k},\theta)^2+V(\mathbf{k})^2+E(\mathbf{k})^2}},
\label{eq:gap}
\end{equation}
with $\chi\neq0$. 

Note that the minimization with respect to $\theta$, $\partial \mathcal{F}/\partial\theta=0$, fixes the phase. Moreover, the limit $\chi\to0$ gives the threshold $U_c(\epsilon,\theta)$ for finite $\chi$. Since $|\bd|$ vanishes only linearly at the Dirac points, the integral is finite and $U_c>0$. The bare hybridization in the denominator raises $U_c$. 
%%%%%%%%%%%%%%%%%%%%%%%%%%%%
\begin{figure}[t]
\includegraphics[width=\columnwidth]{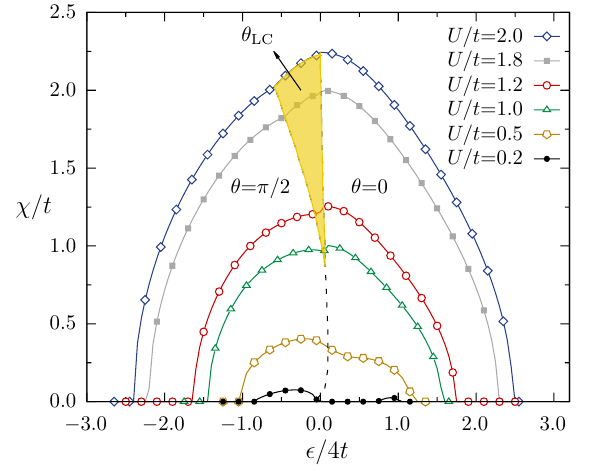}
\caption{(Color online) Order parameter, $\chi/t$, as a function of the band splitting, $\epsilon/4t$, at half-filling, for different values of the interaction $U/t$, and fixed value of hybridization, $V/t=0.1$. The two regimes, $\theta=\pi/2$ and $\theta=0$, are separated by a narrow range with $\theta_{\text{LC}}<\pi/2$ for $U/t\gtrsim 1.0$ (yellow region). The loop current phase only appears for high values of interaction and small negative values of band splitting.}\label{fig:chixe0_varui_vi01}
\end{figure}
%%%%%%%%%%%%%%%%%%%%%%%%%%%%

The results are obtained solving numerically the self-consistent equations and checking if they minimize the free energy density. We use a 300$\times$300 mesh, refined to 500$\times$500 in selected cases, of $k$-points in the first Brillouin zone. We take $k_{\text{B}}=1.0$ and choose temperature $T=0.00001$ as the limit $T\rightarrow0$.

In Fig.~\ref{fig:chixe0_varui_vi01}, we present the ground state phase diagram in terms of the amplitude  of the order parameter, $\chi/t$, as a function of the band splitting $\epsilon/4t$, at half-filling, i.e., $n_{\text{tot}}=1.0$, for different values of the interaction $U/t$. The numerical solution presents three regimes (phases), as discussed before: $\theta=0$ (excitonic), predominant for $\epsilon/4t>0$; $\theta=\pi/2$ (orbital), for values of $\epsilon/4t<0$; and $\theta_{\text{LC}}$ (generic $\theta$ to characterize the loop current phase) that emerges for high values of interaction only, that is, $U/t\gtrsim1.0$ (colored region), in the limit of our resolution. For large values of $U/t~(U/t\gtrsim1.0)$ the three phases spread out within the ground state phase diagram, as expected, since $\chi \propto U$. On the other hand, the magnitude of $\chi/t$ decreases as $|\epsilon/4t|$ increases, that is, increasing  the band splitting is detrimental to all three phases. Our numerical results show that the flux phase is more sensitive to the band splitting since it only appears for small values of $|\epsilon/4t|$. In the opposite regime, that is, for $U/t$ small enough, $U/t\simeq0.2$, the phase diagram splits into two separate regions and there is no emergence of flux phase.
%%%%%%%%%%%%%%%%%%%%%%%%%%%%%%%%%
\begin{figure}[t]
\centering
\includegraphics[width=0.9\columnwidth]{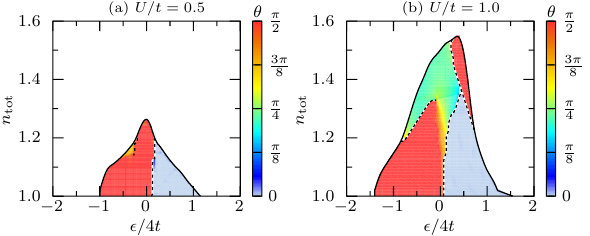}
\vspace{0.3cm}
\includegraphics[width=0.9\columnwidth]{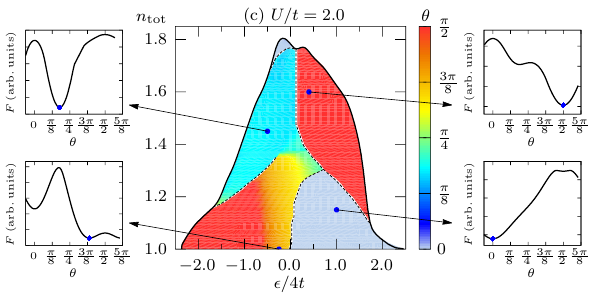}
\caption{ (Color online) Ground state phase diagrams showing the phase $\theta$ of the order parameter  as function of $n_{\text{tot}}$ and $\epsilon/4t$.~(a) $U/t=0.5$,~(b) $U/t=1.0$, and~(c) $U/t=2.0$. The white lines represent first-order phase transitions from one value of $\theta$ to another. For $U/t\sim$1.0, the flux phase, where $0<\theta_{\text{LC}}<\pi/2$, appears in between two distinct phases close to half-filling. The insets show the free energy density as a function of $\theta$, and the arrows link the specific phases in the phase diagram to their corresponding global minima of the free energy density (blue dots). Dashed lines represent first-order phase transitions.}\label{fig:ntxes0_theta01}
\end{figure}
%%%%%%%%%%%%%%%%%%%%%%%%%%%%%%%%

We can also investigate the system away from half-filling, i.e, varying the occupation number, which mimics  doping the system. In Fig.~\ref{fig:ntxes0_theta01} we show the ground state phase diagram of the model as a function of total occupation ($n_{\mathrm{tot}}$) and band splitting $\epsilon/4t$, for three distinct values of $U/t$. For $U/t=0.5$, the system presents a dome where $\chi \neq 0$ for small values of band splitting, $-1.0 \le \epsilon/4t \le 1.0$, and occupation between $1.0 \le n_{\mathrm{tot}} \le 1.3$. The system undergoes a first-order phase transition from $\theta=\pi/2$ (red) to $\theta=0$ (gray) as a function of $\epsilon/4t$, see Fig.~\ref{fig:ntxes0_theta01}~(a). Also note that away from half-filling, i.e., at $n_{\mathrm{tot}}\sim1.15$ and $\epsilon/4t\sim-0.5$, emerges a tiny region where the system exhibits a flux phase (yellow region) even for small values of $U/t$ . The dashed lines separating the orbital and excitonic phases, close to $\epsilon/4t \sim 0$, in Fig.~\ref{fig:ntxes0_theta01}~(a) indicate that the system undergoes a first-order phase transition between orbital and excitonic phases for small $U/t$. As we increase de magnitude of $U/t$ we obtain a more rich ground state phase diagram. For $U/t=1.0$, the three phases where $\chi \neq 0$ spread out and give rise to a narrow range, between $\theta=\pi/2$ and $\theta=0$, where a flux phase emerges and varies gradually from $\theta=\pi/2$, and abruptly changes to $\theta=0$. Away from half-filling, we find a region of flux phase that is characterized by an intermediate value of $\theta_{\text{LC}}$ close to $\pi/4$ (light green). This phase appears between an orbital phase (red) and an excitonic (gray) phase for positive values of $\epsilon/4t$, see Fig.~\ref{fig:ntxes0_theta01}~(b). Increasing further the magnitude of the interaction, $U/t=2.0$, the flux phase ($\theta_{\text{LC}}$) is well stabilized and the different regimes are pronounced, see Fig.~\ref{fig:ntxes0_theta01}~(c). To explicitly show the solutions that minimize the free energy density, we present in the insets of Fig.~\ref{fig:ntxes0_theta01}~(c), the variation of the free energy density as a function of $\theta$, for four combinations of $n_{\mathrm{tot}}$ and $\epsilon/4t$ in different regions of the phase diagram. The arrows point to the global minima (blue dots) of the free energy density representing each phase in the phase diagram of Fig.~\ref{fig:ntxes0_theta01}~(c).

\begin{figure}[t]
	\centering
	\includegraphics[width=1\columnwidth]{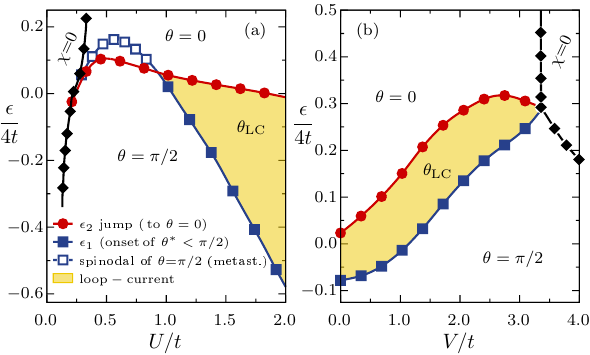}
	\caption{(Color online) Ground state phase diagrams as a function of $\epsilon/4t$ and (a)~$U/t$ for fixed $V/t=0.1$, and (b)~$V/t$ for fixed $U/t=1.2$. We consider half-filling in both cases. For $U/t \le 1.0$ the system undergoes a first-order phase transition from orbital to excitonic phase as a function of the band splitting. For $U \ge 1.0$ there is a window where the flux phase emerges (yellow region). We also obtain the minimum value of interaction $U_c$ necessary to give rise to $\chi \neq 0$ (black squares), which is consistent with Eq.~(\ref{eq:gap}). The hybridization allows the emergence of flux phase for different values of band splitting. For large values of both band splitting and hybridization, $\chi$ vanishes.} \label{fig:es0xui_es0xvi_01}
\end{figure}

In Fig.~\ref{fig:es0xui_es0xvi_01}~(a) we summarize the results for half-filling: for small values of $U/t$, the system undergoes a first-order phase transition from $\theta=\pi/2$ to $\theta=0$ as a function of $\epsilon/4t$. On the other hand, for high values of $U/t$, that is, for $U \ge 1.0$, the flux phase with generic $\theta$ ($\theta_{\text{LC}}$) emerges (yellow region), as already discussed in Fig.~\ref{fig:chixe0_varui_vi01}. The first-order phase transition is followed by a metastable region (empty squares), where the spinodal minimum is still found in the free energy density inside the $\theta=0$ phase (not shown). We also show in Fig.~\ref{fig:es0xui_es0xvi_01}~(a) the values of the threshold $U_c$ (black squares), i.e., the minimum value of interaction necessary to give rise to $\chi \neq 0$, in agreement with Eq.~(\ref{eq:gap}). In Fig.~\ref{fig:es0xui_es0xvi_01}~(b), we show the variation of $\theta$ as a function of $\epsilon/4t$ and $V/t$ for fixed $U/t=1.2$. It turns out that the hybridization allows the emergence of flux phase for positive values of $\epsilon/4t$, that is, $V$ also controls the window of band splitting where $\theta_{\text{LC}}$ phase emerges, i.e., between $-0.1 \le \epsilon/4t \le 0.35$ for the parameters of the Fig.~\ref{fig:es0xui_es0xvi_01}~(b). Also note that the value of $\chi/t$ decreases (not shown) and vanishes for high values of $V/t$ and band splitting.
%%%%%%%%%%%%%
%%%%%%%%%%%%%%%%%%%%%%%%%%%

\begin{figure}[h!]
\centering
\includegraphics[width=\columnwidth]{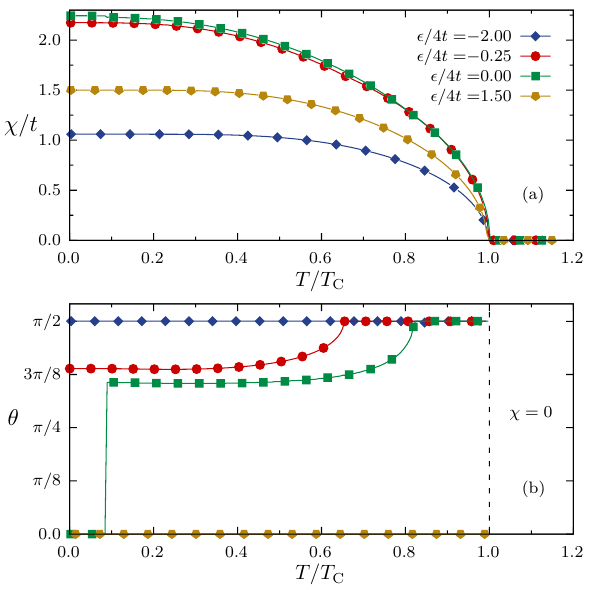}
\includegraphics[width=\columnwidth]{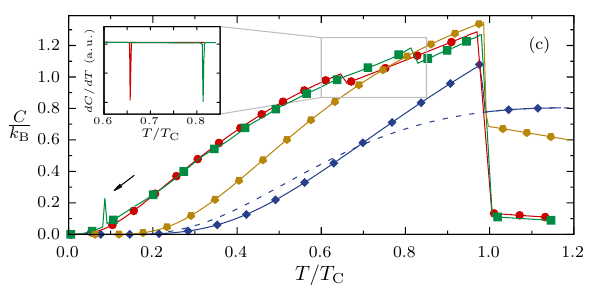}
\includegraphics[width=\columnwidth]{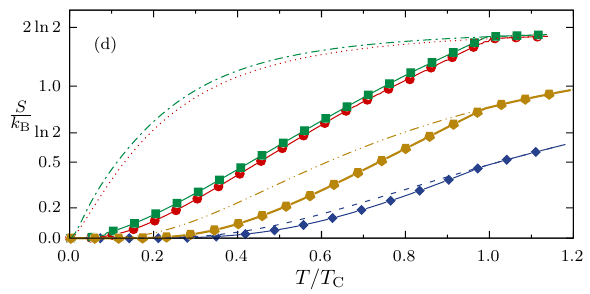}
\caption{(Color online) Variation of (a) $\chi/t$, (b) $\theta$, (c) $C/k_{\text{B}}$, and (d) $S/k_{\text{B}}$  as a function of $T/T_C$, the reduced temperature, for different values of $\epsilon/4t$. The occupation is fixed at $n_{\text{tot}}=1.0$, the interaction is $U/t=2.0$, and the hybridization is $V/t=0.1$. The magnitude of $\chi/t$, for low temperatures, is affected by the value of the phase $\theta$ and goes to zero at the transition point. The system exhibits continuous or abrupt changes in $\theta$ depending on the bands splitting. The system undergoes a Lifshitz transition when $\theta_{\text{LC}} \rightarrow \theta = \pi/2 $, which is evident in the derivative of the specific heat curves for flux phases (inset). The entropy release per site for the flux phase tends to a saturation value of $2 \ln 2$ for high temperatures.} \label{fig:chixtemp_n2_u02_e0_10}
\end{figure}

The effect of temperature on the thermodynamic properties is presented in Fig.~\ref{fig:chixtemp_n2_u02_e0_10} for four different values of $\epsilon/4t$. In panel~(a), the amplitude of the order parameter $\chi(T)/t$ decreases as $T/T_{\text{C}}$ increases and goes to zero at the transition point, $T/T_{\text{C}}=1.0$. Although the results for the values of  $\epsilon/4t=-0.25$ and $\epsilon/4t=0.0$ look similar, small differences appear in the $\chi(T)/t$  curves. These are associated with changes of the phase  $\theta$ of the order parameter, which impact their amplitudes. In the former case, as temperature  reaches the value $T/T_{\text{C}} \approx 0.65$ there is a smooth transition from the loop current phase, with $\theta \approx 3\pi/8$ at zero-temperature, to the $\theta=\pi/2$ phase, as can be seen in Fig.~\ref{fig:chixtemp_n2_u02_e0_10}~(b) (red circles). At this point, there is a Lifshitz transition associated with a gap closing for $\theta=\pi/2$. The same behavior is observed for $\epsilon/4t = 0.00$ (green squares), at $T/T_{\text{C}} \approx 0.8$. As shown in Fig.~\ref{fig:chixtemp_n2_u02_e0_10}~(c) these finite temperature Lifshitz transitions also give rise to small kinks in the specific heat curves, that become more evident in the derivatives $(dC/dT)$, as shown in the inset of Fig.~\ref{fig:chixtemp_n2_u02_e0_10}~(c).
%%%%%%%%%%%%%%%%%%%%%%%%%%%%%%%%%%%
%%%%%%%%%%%%%%%%%%%%%%%%%%

In the case of $\epsilon/4t=0.00$, the phase $\theta$ goes to zero discontinuously as temperature decreases. This gives rise  to a pronounced peak in the specific heat at small $T/T_{\text{C}}$, characteristic of the first-order phase transition from the phase  $\theta_{\text{LC}}$ to $\theta=0$, as can be seen in Fig.~\ref{fig:chixtemp_n2_u02_e0_10}~(c), indicated by a small dark arrow close to $T/T_{\text{C}}\sim0.09$. 
Notice that the values $\epsilon/4t=-2.00$ and $\epsilon/4t=1.50$ lie at opposite ends of the phase diagram in Fig.~\ref{fig:ntxes0_theta01}. The former negative value corresponds to a fixed  value of $\theta=\pi/2$ for all temperatures where the amplitude $\chi$ is finite. The latter positive case corresponds to a fixed $\theta=0$. In these cases the  specific heat varies smoothly with temperature up to $T/T_{\text{C}}=1.0$, where it exhibits the characteristic mean-field jump associated with the vanishing of the amplitude of the order parameter. 

For comparison, we also show in Fig.~\ref{fig:chixtemp_n2_u02_e0_10}~(c), the specific heat curves of the non-interacting problem (dashed lines) for the corresponding values of $\epsilon/4t$. For values of $|\epsilon/4t| > 1$,  the specific heat rises exponentially with temperature since there is gap in the spectrum, as discussed previously. For  $|\epsilon/4t| < 1$, the specific heat rises linearly with temperature, characteristic of a Dirac semi-metal in two dimensions.  In the interacting case, the phases with  $\theta= 0$ and $\theta=\pi/2$, for $|\epsilon/4t| > 1$, still present a large suppression of the specific heat at low temperatures. On the other hand, the loop current phases with generic $\theta$, for $|\epsilon/4t| < 1$, have a substantially larger specific heat in the same temperature range. In this case the specific heat is quite different from the corresponding non-interacting problem.  Finally, notice that at high temperatures, above the critical temperature, the specific heat of the interacting and non-interacting systems coincide, as expected.

Fig.~\ref{fig:chixtemp_n2_u02_e0_10}~(d) shows the behavior of the entropy for both, interacting (continuous line dots) and non-interacting (dashed lines) systems, for the same parameters of Fig.~\ref{fig:chixtemp_n2_u02_e0_10}~(c). The entropy results mimic the behavior of the specific heat curves. Notice that for the flux phases, the entropy per site released at $T/T_{\text{C}}=1.0$, corresponds to the full entropy, $S_F=2 \ln 2$, of a system of spinless fermions. 

%%%%%%%%%%%%%%%%%%%%%%%%%%%%%%%%%%%%%%%%%%%%%
\section{Landau free energy}\label{landau}
%%%%%%%%%%%%%%%%%%%%%%%%%%%%%%%%%%%%%%%%%%%%%

Finally, it is interesting to see how we can discuss our results in the framework of a Landau theory. For this purpose we  write  the order parameter in terms of its real and imaginary components, $\chi=\chi_R + i \chi_I$. The symmetries of the problem restrict the free energy, which is given by, 
\begin{equation}
F=a_R\chi_R^2+a_I\chi_I^2+b_R\chi_R^4+b_I\chi_I^4+2c\,\chi_R^2\chi_I^2+\dots
\label{eq:landau}
\end{equation}
to lowest order in an expansion in terms of the order parameters. A bilinear coupling $\chi_R\chi_I$ and odd powers of either component are forbidden since they are odd under $\mathcal{T}$.
The moment induced by the loop current requires both $\chi_R$ and $\chi_I$ to be finite, $\mu\propto \chi_r \chi_I=(1/2) \chi^2 \sin 2\theta$. 

At quadratic order $F=\chi^2[A+B\cos2\theta]$, such that at the onset of order $\theta$ is pinned to $0$ or $\pi/2$, depending on the sign of $B=(a_R-a_I)/2$. This is the reason the self-consistent order appears first as $\theta=0$ or $\theta=\pi/2$ and  the generic phase needs strong coupling. 

The generic phase, with both $\chi_R$ and $\chi_I$ condensed, is a coexistence phase that requires both quadratic coefficients to be negative and a quartic coupling $c<\sqrt{b_Rb_I}$. It is entered from $\theta=\pi/2$ by a continuous transition at $\epsilon_1$, where $\chi_R$ condenses in the presence of $\chi_I$, and it is left at $\epsilon_2$ by a first-order transition.

The generic phase has four degenerate states, $(\pm\chi_R,\pm\chi_I)$, related by $\mathcal{P}$ and $\mathcal{T}$. The symmetry broken at the onset of loop currents is therefore $\mathbb Z_2\times\mathbb Z_2$, and the corresponding classical transition is in the Ashkin--Teller universality class, as argued by Aji and Varma for the loop-current order of the cuprates~\cite{Vivek}.

%%%%%%%%%%%%%%%%%%%%%%%%%%%%%%%%%%%%%%%%%%%%%%%%%%%%
\section{Conclusions}\label{conclusions}
%%%%%%%%%%%%%%%%%%%%%%%%%%%%%%%%%%%%%%%%%%%%%%%%%%%%

In this work, we studied the existence and stability of flux phases in a square lattice with triangular plaquettes. We considered a two-band system with orbitals of opposite parities with an antisymmetric mixing. The non-interacting model is topologically non-trivial with two Dirac points and a line of zero-energy modes connecting them. We then included repulsive interactions between spinless fermions on different orbitals in nearest-neighbors  and next-nearest-neighbor sites. The latter interactions act only along one of the diagonals of the square lattice. The different competing phases of the interacting model are characterized by a complex order parameter with an amplitude $\chi$ and a phase $\theta$. We find three different phases depending on the value of $\theta$.
The phase with $\theta=0$ preserves  time reversal invariance of the non-interacting system and is identified with a conventional excitonic insulator. The phase with $\theta=\pi/2$ breaks time reversal symmetry, but retains spatial inversion symmetry, $\mathcal{P}$. It has two Dirac points and zero-energy surface modes, which are protected  by $\mathcal{P}$. This semi-metallic phase supports orbital loop currents  but with no net charge transport along the bonds in the plaquettes. 

Furthermore, for $0 < \theta < |\pi/2|$, we identify the loop current phase ($\theta_{\text{LC}}$) that breaks time reversal and inversion symmetry. It supports current loops that circulate in the triangular plaquettes, giving rise to orbital magnetic moments that cancel in a unit square. Using conventional values for the hopping amplitudes, hybridization and Coulomb repulsion, we calculated the orbital moments that turn out to be of the order of $10^ {-2} \mu_B$. In our two-band model the loop-current phase appears in an insulating state, whenever the hybridization is finite. We have obtained the anapole moment that characterizes  this  flux phase and pointed out that it is similar to the $\theta_{II}$ phase proposed by Varma~\cite{Varma1997,Varma2006} for the pseudogap regime of the cuprates.

We use a self-consistent calculation to determine the amplitude and phase $\theta^*$ of the order parameter that minimizes the free energy density for different parameters of the model. This was carried out for the ground state and also for finite temperatures and doping. These results allow to obtain general phase diagram where the different phases are displayed for values of the mismatch $\epsilon/4t$ between the center of the bands, the short range Coulomb repulsion $U/t$, the hybridization $V/t$, besides temperature and doping. The flux phase is favored for small mismatches and large values of the Coulomb repulsion. In this sense it is a strong coupling phase restricted to large values of $U/t \gtrsim 1.0$. The transition between the different $\theta$ phases can be continuous as for the orbital current to the flux phase or discontinuous (first order) as that from the flux to the excitonic phase.
We have obtained the temperature dependence of the order parameter, and calculated thermodynamic quantities as the specific heat and entropy for different phases. The former is sensitive to the transitions between the different phases as temperature increases, whether these transitions occur continuously or discontinuously. We point out the appearance of a  Lifshitz transition that occurs as the system evolves from the flux phase to the orbital phase as temperature increases.

Our two-band model is suitable to discuss hidden order phases as occurs, for example in the heavy fermion system URu$_2$Si$_2$. The large specific heat anomaly at the transition is associated with the amplitude of the order parameter, while the observable orbital moments turn out to be small in spite of the large release of entropy at $T_{\text{C}}$. Although the physics of this system is beyond the present model, our analysis and concepts developed here represent a possible extrapolation of  general ideas necessary to describe this compound.  A more appropriate microscopic description of this system is left for future work.  

Although the non-interacting Hamiltonian of our model, as well as the interacting $\theta=\pi/2$ phase  are topologically non-trivial, the generic loop current and the excitonic phases are  trivial insulators. The former is associated with a breakdown of inversion symmetry of the $\pi/2$-phase as, for example,  the control parameter $\epsilon$ is varied. Then the transition from the $\theta=\pi/2$ to the flux phase can be identified with a topological phase transition.

The present model allows for a detailed study of topological properties and competition between phases, including a flux phase. We express the loop currents in terms of standard well-known parameters that allow for a detailed calculation of these quantities and the associated orbital moments. Our work sheds light on several aspects of these new states of condensed matter.

%%%%%%%%%%%%%%%%%%%%%%%%%%%
\section{Acknowledgements}
%%%%%%%%%%%%%%%%%%%%%%%%%%%%

We acknowledge the support of the INCT project Advanced Quantum Materials, involving the Brazilian agencies CNPq (Proc. 408766/2024-7), FAPESP (Proc.2025/27091-3), and CAPES. MAC would like to thank the Brazilian National Council for Scientific and Technological Development (CNPq),  Grant Number 305810/2020-0, and the Foundation for Support of Research in the State of Rio de Janeiro (FAPERJ), Grant Number 201223/2021, for partial financial support. E.S. acknowledges FAPERJ for financial support. DR would like to thank the Aux\'{i}lio B\'{a}sico \`{a} Pesquisa (APQ1), Grant Number SEI-260003/006384/2024, Ref.:E-26/210.969/2024 from FAPERJ, and the Peruvian Agency CONCYTEC for financial support through Grant Number PE501096507-2025-PROCIENCIA.  We also acknowledge useful discussions with Frederic Bourdarot, Philippe Bourges, Claudine Lacroix and Yvan Sidis.
%

%%%%%%%%%%%%%%%%%%%%%%%%%%%
\section*{Disclaimer}
%%%%%%%%%%%%%%%%%%%%%%%%%%%
Under authors' discretion, Anthropic's Claude (Opus 5.5) was used to develop candidate mathematical derivations, and also to improve the manuscript's presentation. The authors independently verified the AI-assisted content, revised it as needed, and take full responsibility for the work's accuracy and scientific content.

%%%%%%%%%%%%%%%%%%%%%%%%%%%%%%%%
\appendix
%%%%%%%%%%%%%%%%%%%%%%%%%%%%%%%%%%%%%%%%%%%%%%%%%%%%%%%%%%%%%%%%%%%%%

%%%%%%%%%%%%%%%%%%%%%%%%%%%%%%%%%%%%%%%%%%%%%
\section{Current operator from the continuity equation}\label{app1}
%%%%%%%%%%%%%%%%%%%%%%%%%%%%%%%%%%%%%%%%%%%%%%

For a single hopping term $H_{\boldsymbol\delta}=\tau\,a^\dagger_i b_j+{\rm h.c.}$,
with $a,b\in\{c,p\}$ and $j=i+\boldsymbol\delta$, the Heisenberg equation of motion for the local densities gives
\begin{equation}
\dot n^a_i=i[H_{\boldsymbol\delta},n^a_i]
=-i\left(\tau\,a^\dagger_i b_j-\tau^*\,b^\dagger_j a_i\right)
\equiv-\hat J^{ab}_{i\to j}\label{eq:cont}~,
\end{equation}
which defines the current operator of this channel. It is equivalently obtained from a Peierls substitution, $\tau\to\tau e^{iA_{ij}}$, as
$\hat J^{ab}_{i\to j}=\partial H/\partial A_{ij}$, and its expectation value is given by
\begin{equation}
\hat J^{ab}_{i\to j}=i\left(\tau\,a^\dagger_i b_j-\tau^*\,b^\dagger_j a_i\right) \Longrightarrow \langle\hat J^{ab}_{i\to j}\rangle=-2\,{\rm Im}\big[\tau\,\langle a^\dagger_i b_j\rangle\big]\label{eq:Jab}~.
\end{equation}

The correlation function has the same operator ordering as the hopping term. Eq.~(\ref{eq:Jab}) is the particle current from $i$ to $j$ (units $e=\hbar=1$; the physical current is $e/\hbar$ times the result).

Each bond $i \to i +\boldsymbol\delta$ of Fig.~\ref{fig1} carries four such channels. Writing $\tilde H$ of Eq.~(\ref{Pauli3}) in real space, their amplitudes are
\begin{center}
\begin{tabular}{lcc}
\hline\hline
\ \ \ \ \ \ \ channel \ \ \ \ \ \ & \ \ \ \ \ amplitude $\tau$ \ \ \ \ \  & \ \ \ bonds \ \ \ \\
\hline
$c_i \to c_{i+\boldsymbol\delta}$ & $-t$ & $\hat x,\hat y$\\
$p_i \to p_{i+\boldsymbol\delta}$ & $+t$ & $\hat x,\hat y$\\
$c_i \to p_{i+\boldsymbol\delta}$ & $t_{\boldsymbol\delta}$ & $\hat x,\hat y,\hat d$\\
$p_i\to c_{i+\boldsymbol\delta}$ & $t'_{\boldsymbol\delta}$ & $\hat x,\hat y,\hat d$\\
\hline\hline
\end{tabular}
\end{center}
with $\hat d=\hat x+\hat y$. The inter-orbital amplitudes are identified from the expansion,
\begin{align}
\gamma(\mathbf k,\theta)-iV(\mathbf k)
&=e^{ik_x}\big(V-e^{i\theta}\chi\big)-e^{-ik_x}\big(V+e^{-i\theta}\chi\big)\nonumber
\\
&+e^{ik_y}\big(V-e^{i\theta}\chi\big)-e^{-ik_y}\big(V+e^{-i\theta}\chi\big)\nonumber\\
&+e^{i(k_x+k_y)}\big(\sqrt2V-\sqrt2e^{-i\theta}\chi\big)\nonumber
\\
&-e^{-i(k_x+k_y)}\big(\sqrt2V+\sqrt2e^{i\theta}\chi\big),
\label{eq:expansion}
\end{align}
where we used Eqs.~(\ref{vk}) and~(\ref{gamma}) with $V_d=\sqrt2V$ and $\tilde\chi=\sqrt2\chi$. The coefficient of $e^{i\mathbf k\cdot\boldsymbol\delta}$ is the amplitude $t_{\boldsymbol\delta}$ of the channel
$c_{i}\to p_{i+\boldsymbol\delta}$, and the complex conjugate of the coefficient of $e^{-i\mathbf k\cdot\boldsymbol\delta}$ is the amplitude
$t'_{\boldsymbol\delta}$ of the channel $p_i \to c_{i+\boldsymbol\delta}$,
\begin{align}
t_x=t_y&=V-e^{i\theta}\chi, & t'_x=t'_y&=-\big(V+e^{i\theta}\chi\big),
\label{eq:tx}
\end{align}
and
\begin{align}
t_d&=\sqrt2\big(V-e^{-i\theta}\chi\big), & t'_d&=-\sqrt2\big(V+e^{-i\theta}\chi\big).
\label{eq:td}
\end{align}

The two inter-orbital channels of the same bond have different amplitudes, and both must be kept.

It is easier to work in momentum space, where
\begin{equation}
\langle a^\dagger_i b_j\rangle=\frac1N\sum_{\mathbf k}e^{i\mathbf k\cdot\boldsymbol\delta}\,
\langle a^\dagger_{\mathbf k}b_{\mathbf k}\rangle ,
\label{eq:ft}
\end{equation}
so that each channel current is
\begin{equation}
I^{ab}_{\boldsymbol\delta}=\langle\hat J^{ab}_{i\to j}\rangle
=-\frac{2}{N}\,{\rm Im}\left[\tau\sum_{\textbf{k}}\,e^{i\mathbf k\cdot\boldsymbol\delta}\,
\langle a^\dagger_{\mathbf k}b_{\mathbf k}\rangle\right].
\label{eq:Ik}
\end{equation}

%%%%%%%%%%%%%%%%%%%%%%%%%%%%%%%%%%%%%%%%%%%%%%%%%%%%%%%
\section{Correlation functions and bond currents}\label{app2}
%%%%%%%%%%%%%%%%%%%%%%%%%%%%%%%%%%%%%%%%%%%%%%%%%%%%%%%

The correlation functions follow from the Green's function
$\mathbf G(\mathbf k,\theta)=\big(\omega I-\tilde{\mathcal H}(\mathbf k,\theta)\big)^{-1}$ and the fluctuation-dissipation theorem, as in the usual treatment. At $T=0$ and half-filling, the lower band $\omega_-=-|\mathbf d|$ is filled, and
\begin{align}
\langle c^\dagger_{\mathbf k}p_{\mathbf k}\rangle&=-\frac{\gamma(\mathbf k,\theta)+iV(\mathbf k)}{2|\mathbf d(\mathbf k)|}~; &
\langle p^\dagger_{\mathbf k}c_{\mathbf k}\rangle&=-\frac{\gamma(\mathbf k,\theta)-iV(\mathbf k)}{2|\mathbf d(\mathbf k)|},
\label{eq:corr1}\\
\langle c^\dagger_{\mathbf k}c_{\mathbf k}\rangle&=\frac12\left(1-\frac{E(\mathbf k)}{|\mathbf d(\mathbf k)|}\right)~; &
\langle p^\dagger_{\mathbf k}p_{\mathbf k}\rangle&=\frac12\left(1+\frac{E(\mathbf k)}{|\mathbf d(\mathbf k)|}\right).
\label{eq:corr2}
\end{align}

Replacing Eqs.~(\ref{eq:corr1}) and (\ref{eq:corr2}) into Eq.~(\ref{eq:Ik}) gives the four channel currents. The two inter-orbital channels are
\begin{align}
I^{cp}_{\boldsymbol\delta}&=\frac{1}{N}\sum_{\textbf{k}}\,
{\rm Im}\left[\frac{t_{\boldsymbol\delta}\,e^{i\mathbf k\cdot\boldsymbol\delta}\,
\big(\gamma(\mathbf k,\theta)+iV(\mathbf k)\big)}{|\mathbf d(\mathbf k)|}\right],
\label{eq:Icp}\\
I^{pc}_{\boldsymbol\delta}&=\frac{1}{N}\sum_{\textbf{k}}\,
{\rm Im}\left[\frac{t'_{\boldsymbol\delta}\,e^{i\mathbf k\cdot\boldsymbol\delta}\,
\big(\gamma(\mathbf k,\theta)-iV(\mathbf k)\big)}{|\mathbf d(\mathbf k)|}\right],
\label{eq:Ipc}
\end{align}
and the two intra-orbital channels, present on the $\hat x$ and $\hat y$ bonds only, add up to
\begin{equation}
I^{cc}_{\boldsymbol\delta}+I^{pp}_{\boldsymbol\delta}
=-\frac{2t}{N}\sum_{\textbf{k}}\,
\frac{\sin(\mathbf k\cdot\boldsymbol\delta)\,E(\mathbf k)}{|\mathbf d(\mathbf k)|}.
\label{eq:Icc}
\end{equation}

The total current on the bond is
\begin{equation}
I_{\boldsymbol\delta}=I^{cc}_{\boldsymbol\delta}+I^{pp}_{\boldsymbol\delta}+I^{cp}_{\boldsymbol\delta}+I^{pc}_{\boldsymbol\delta}\label{eq:Itot}~.
\end{equation}

Combining the two inter-orbital channels, it can be written in a single formula,
\begin{align}
I_{\boldsymbol\delta}=\frac{1}{N}\sum_{\textbf{k}}\,\frac{1}{|\mathbf d(\mathbf k)|}
\Big\{{\rm Im}\Big[e^{i\mathbf k\cdot\boldsymbol\delta}
\Big((t_{\boldsymbol\delta}+t'_{\boldsymbol\delta})\,\gamma(\mathbf k,\theta)\nonumber
\\
+i(t_{\boldsymbol\delta}-t'_{\boldsymbol\delta})\,V(\mathbf k)\Big)\Big]
-2t\,\sin(\mathbf k\cdot\boldsymbol\delta)\,E(\mathbf k)\Big\},
\label{eq:Isingle}
\end{align}
where the last term is absent for the diagonal bond. 

From Eqs.~(\ref{eq:tx}) and (\ref{eq:td}), $t_x+t'_x=-2\chi e^{i\theta}$, $t_x-t'_x=2V$, $t_d+t'_d=-2\sqrt2\chi e^{-i\theta}$
and $t_d-t'_d=2\sqrt2V$: the order parameter enters the bond current through $t_{\boldsymbol\delta}+t'_{\boldsymbol\delta}$, and the bare hybridization through $t_{\boldsymbol\delta}-t'_{\boldsymbol\delta}$. Eq.~(\ref{eq:Isingle}) is identical to $I_{\boldsymbol\delta}=\partial E_0/\partial\varphi_{\boldsymbol\delta}$; the derivative of the ground-state energy
\begin{equation}
E_0(\theta)=-\frac{1}{N}\sum_{\textbf{k}}\,|\mathbf d(\mathbf k,\theta)|
\label{eq:E0}
\end{equation}
with respect to a Peierls phase $\varphi_{\boldsymbol\delta}$, placed on all four channels of every $\boldsymbol\delta$ bond, $\tau\to\tau\,e^{i\varphi_{\boldsymbol\delta}}$ for $-t$, $+t$,
$t_{\boldsymbol\delta}$ and $t'_{\boldsymbol\delta}$, which follows from the Hellmann-Feynman theorem and provides an independent check. The phase $\varphi_{\boldsymbol\delta}$ is the line integral of the vector potential along the bond. 

%%%%%%%%%%%%%%%%%%%%%%%%%%%%%%%%%%%%%%%%%%%%%%%
\section{Orbital current}\label{app3}
%%%%%%%%%%%%%%%%%%%%%%%%%%%%%%%%%%%%%%%%%%%%%%%

The two inter-orbital channels of a bond convert electrons between the two orbitals in different ways. Let
\begin{equation}
F^{\to}_{\boldsymbol\delta}=\langle\hat J^{cp}_{\boldsymbol\delta}\rangle, \text{where} \ \ \hat J^{cp}_{\boldsymbol\delta}=i\big(t_{\boldsymbol\delta}\,c^\dagger_i p_{\mathbf i+\boldsymbol\delta}
-t^*_{\boldsymbol\delta}\,p^\dagger_{i+\boldsymbol\delta}c_{i}\big),
\label{eq:Ffwd}
\end{equation}
be the flow of electrons from $c_i$ to $p_{i+\boldsymbol\delta}$,
and
\begin{equation}
F^{\leftarrow}_{\boldsymbol\delta}=-\langle\hat J^{pc}_{\boldsymbol\delta}\rangle, \text{where} \ \
\hat J^{pc}_{\boldsymbol\delta}=i\big(t'_{\boldsymbol\delta}\,p^\dagger_{i}c_{i+\boldsymbol\delta}
-t'^*_{\boldsymbol\delta}\,c^\dagger_{i+\boldsymbol\delta}p_{i}\big),
\label{eq:Fbwd}
\end{equation}
the flow from $c_{i+\boldsymbol\delta}$ to $p_i$; here $\hat J^{pc}_{\boldsymbol\delta}$ measures the flow from $p_i$ to $c_{i+\boldsymbol\delta}$, hence the minus sign. Both processes convert an electron from $c$ to $p$, one moving it forward and the other backward along the bond. The inter-orbital part of the charge current along
$+\boldsymbol\delta$ is their difference,
$I^{cp}_{\boldsymbol\delta}+I^{pc}_{\boldsymbol\delta}=F^{\to}_{\boldsymbol\delta}-F^{\leftarrow}_{\boldsymbol\delta}$,
and we define the orbital current as their sum,
\begin{equation}
J^{\rm orb}_{\boldsymbol\delta}=F^{\to}_{\boldsymbol\delta}+F^{\leftarrow}_{\boldsymbol\delta}=\big\langle\hat J^{cp}_{\boldsymbol\delta}-\hat J^{pc}_{\boldsymbol\delta}\big\rangle
=I^{cp}_{\boldsymbol\delta}-I^{pc}_{\boldsymbol\delta}.
\label{eq:Jorb}
\end{equation}

Using Eqs.~(\ref{eq:Icp}) and (\ref{eq:Ipc}),
\begin{align}
J^{\rm orb}_{\boldsymbol\delta}=\frac{1}{N}\sum_{\textbf{k}}\,\frac{1}{|\mathbf d(\mathbf k)|}\,
{\rm Im}\Big[e^{i\mathbf k\cdot\boldsymbol\delta}
\Big((t_{\boldsymbol\delta}-t'_{\boldsymbol\delta})\,\gamma(\mathbf k,\theta)\nonumber
\\
+i(t_{\boldsymbol\delta}+t'_{\boldsymbol\delta})\,V(\mathbf k)\Big)\Big]~,
\label{eq:Jorbk}
\end{align}
for the $\hat x$-bond, we obtain 
\begin{equation}
J^{\rm orb}_x=\frac{1}{N}\sum_{\textbf{k}}\big[2V\sin k_x\,\gamma(\mathbf k)-2\chi\cos(k_x+\theta)\,V(\mathbf k)\big]/|\mathbf{d}|~.
\end{equation}

%%%%%%%%%%%%%%%%%%%%%%%%%%%%%%%%%%%%%%%%%%%%%%%%%%%%%%%%%%%%
\bibliography{loop_twoband_01}
\end{document}